\documentclass[acmsmall,screen]{acmart}
\usepackage{multirow}
\usepackage{tabularx}
\usepackage{graphicx} 
\usepackage{booktabs}
\usepackage{array}
\usepackage{colortbl}
\usepackage[table]{xcolor}
\usepackage{threeparttable}
\usepackage{float}

\newcolumntype{L}{>{\raggedright\arraybackslash}X}
\newcolumntype{C}{>{\centering\arraybackslash}c}
\newcolumntype{G}{>{\columncolor[gray]{0.9}\centering\arraybackslash}p{2.2em}}

\AtBeginDocument{%
  }

\acmJournal{THRI}

\begin{document}

\title{``The Robot Was Listening to Me'': Exploring Neurodivergent Users as Teachers in LLM-Powered Human–Robot Collaboration}

\author{Seungwan Jin}
\email{sjin306@gatech.edu}
\orcid{0009-0006-1531-2148}
\author{Rachel Lowy}
\email{rlowy3@gatech.edu}
\orcid{0000-0003-1940-6441}
\author{Yeonsoo Chang}
\email{ychang410@gatech.edu}
\orcid{0009-0007-6336-9728}
\affiliation{%
  \department{School of Interactive Computing}
  \institution{Georgia Institute of Technology}
  \city{Atlanta}
  \state{Georgia}
  \country{USA}
}

\author{Dongyeop Kang}
\email{kang@etri.re.kr}
\orcid{0000-0001-6224-042X}
\author{Jeyoun Dong}
\email{jydong@etri.re.kr}
\orcid{0009-0009-5979-8938}
\affiliation{%
  \institution{Electronics and Telecommunications Research Institute}
  \city{Daegu}
  \country{Republic of Korea}}

\author{Sehoon Ha}
\email{sehoonha@gatech.edu}
\orcid{0000-0002-1972-328X}
\author{Jennifer G Kim}
\email{jennifer.kim@cc.gatech.edu}
\orcid{0000-0003-3253-3963}
\affiliation{%
  \department{School of Interactive Computing}
  \institution{Georgia Institute of Technology}
  \city{Atlanta}
  \state{Georgia}
  \country{USA}
}

\renewcommand{\shortauthors}{Jin et al.}

\begin{abstract}
Users’ characteristics---such as cognitive profiles or social motivations---shape how they engage with robots in everyday settings, indicating the importance of considering user diversity in Human-Robot Interaction (HRI). In particular, neurodivergent (ND) users' motivations and interaction patterns can differ from neurotypical (NT) users. However, research on robots for ND individuals has often reflected NT-centered design perspectives, which position them as passive recipients rather than active users with agency. This framing risks overlooking how ND users can shape and lead interactions. To better understand how ND and NT users differ in their interaction patterns and the benefits they perceive from collaborating with a robot, we developed an LLM-powered robot dog that enables users to guide it through a collaborative task. We conducted a user study comparing how ND participants---young adults with intellectual and developmental disabilities (IDD)---and NT participants interacted with two robot agents that differed in their interaction features and task performance. Results show that NT participants tended to treat the robot as a functional tool, prioritizing efficiency, while ND participants valued interaction, treating the robot as if it were a teachable partner through feedback and guidance. These interactions fostered self-efficacy and emotional connection. Our findings suggest that robots should move beyond efficiency-centered design, focusing instead on creating opportunities for user agency and engagement that support inclusive collaboration.

\end{abstract}



\maketitle

\section{Introduction}
People’s cognitive profiles and social motivations profoundly shape how they behave and interact with technologies such as robots~\citep{norman1988psychology, ryan2000self}. Therefore, considering user diversity is essential for designing inclusive human–robot interaction (HRI). However, research on robots for neurodivergent (ND) individuals---including autistic people and individuals with intellectual and developmental disabilities---has often drawn on neurotypical (NT)-centered design perspectives~\citep{rizvi2024are}. Many existing works assume that ND individuals should be corrected or trained to fit neurotypical social expectations~\citep{kapp2013deficit, scassellati2012robots}, thereby positioning them as passive receivers---such as therapy recipients, training subjects, or learners guided by robots~\citep{ricks2010trends, saleh2020robot, valentine2020systematic,huijnen2016mapping, valencia2019impact}---rather than recognizing them as capable individuals with their own interaction styles and the agency to shape the interaction~\citep{spiel2019agency}.

These concerns are especially salient as robots become an integral part of our everyday lives, where interaction is not only about assisting with tasks but also about sharing space and supporting user engagement~\citep{young2009toward, gao2025consumer}. Most existing research on domestic robots, such as vacuums or delivery robots~\citep{fortunati2018robotization}, has focused on minimizing idle time~\citep{shiokawa2025beyond} or maximizing productivity~\citep{shiokawa2025beyond, hu2024general}. However, such a perspective often overlooks the social and emotional benefits afforded by increased interactions with a robot---benefits frequently valued by ND users~\citep{dobrosovestnova2022service, moniz2015robots, vishwakarma2024adoption}. To better understand how ND and NT users differ in their interaction patterns and the benefits they perceive from collaborating with a robot, we adopted a learning-by-teaching (LbT) approach, positioning users as helpers or teachers who guide the robot~\citep{rohrbeck2003peer}. We selected this approach because prior research has shown that when ND users teach a robot---whether helping it learn handwriting~\citep{gargot2021it, lemaignan2016learning} or math~\citep{jimenez2017collaborative}---the process supports not only cognitive development, skill acquisition, and metacognitive thinking, but also self-efficacy and engagement~\citep{gargot2021it, lemaignan2016learning, jimenez2017collaborative}. However, most of this work has taken place in educational or therapeutic settings, leaving open the question of how LbT might support ND individuals’ agency and engagement in everyday collaborations with domestic robots.

\begin{figure}[t]
    \centering
    \includegraphics[width=\linewidth, trim={0cm 5.7cm 0cm 5.7cm}, clip]{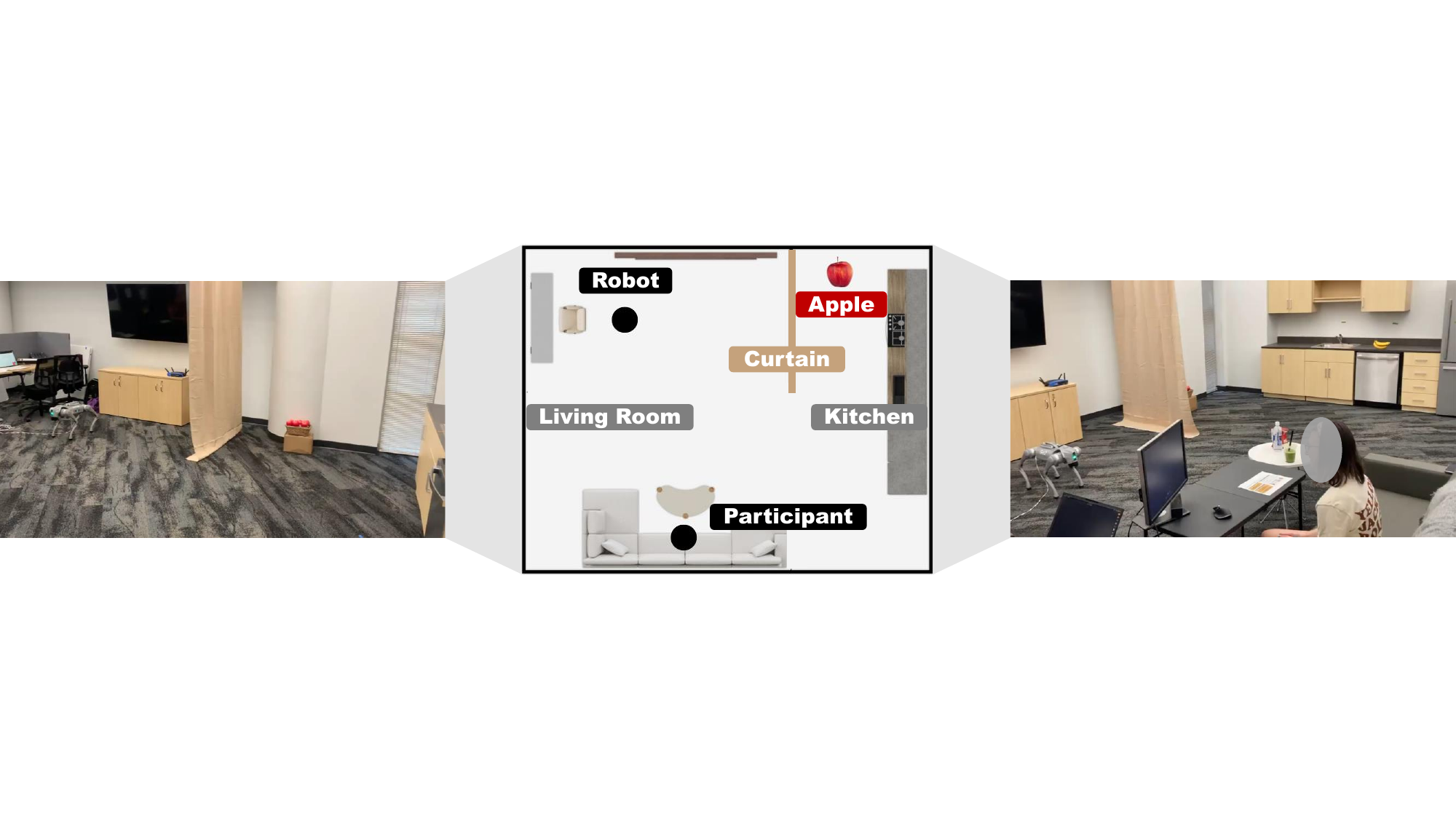}
    \Description{}
    \caption{Experiment setup. A home-like environment with a \textit{living room} and \textit{kitchen} was designed to simulate everyday settings. A \textit{participant} asked the \textit{Go2 robot dog} \cite{unitree} to search for an \textit{apple} and helped it by providing feedback when needed. The apple was placed in the kitchen, visible to the participant but occluded from the robot by a \textit{curtain}. The participant interacted with Go2 through an LLM-based chatbot interface.}
    \label{fig:setup}
\end{figure}

Recent advances in large language models (LLMs) provide a timely opportunity to address this gap. LLMs enable users to interact with robots through natural, adaptive dialogue~\citep{brown2020language}, opening up possibilities for ND individuals to engage with domestic robots by guiding them through conversation. In this work, we focus on young adults with intellectual and developmental disabilities (IDD) as our ND group, and address two research questions: (1) How do ND and NT users differ in their interaction patterns when collaborating with an LLM-powered domestic robot? and (2) What benefits do ND and NT users derive from such collaboration? To address these questions, we explore how ND and NT users engage differently with two domestic robot agents: one designed to maximize task efficiency with minimal dialogue, and the other designed to support dialogic interaction at the expense of efficiency. For this purpose, we developed a robot dog with an LLM-based conversational system, designed to operate in a home-like environment and assist users by locating or delivering objects (Fig.~\ref{fig:setup}). 

Our findings show that NT participants tended to view the robot as a functional tool, emphasizing efficiency and minimal involvement. By contrast, ND participants perceived the robot as a teachable social partner, offering more feedback, experimenting with diverse teaching strategies, and approaching interaction as an opportunity for agency and engagement. These behaviors fostered feelings of self-efficacy and emotional connection, highlighting how individuals may experience and value domestic robots in diverse ways. Building on these insights, we suggest that domestic robots should focus on creating opportunities for inclusive interaction beyond efficiency-centered design.

\section{Related Work}
\subsection{Domestic Robots}
While robots have long been used primarily in industry, advances in robot technologies are now bringing them into households~\citep{kim2025adoption}. Domestic robots are typically defined as autonomous systems that support household activities such as cleaning or delivery~\citep{fortunati2018robotization, soni2024advancing, zachiotis2018survey}. Much of the research in this area has focused on improving their efficiency and functionality~\citep{shiokawa2025beyond, hu2024general, lisondra2025embodied}. For instance, Shiokawa et al. explored ways to enhance the productivity of domestic robots, such as vacuums, by reducing idle time and increasing multi-functionality~\citep{shiokawa2025beyond}. 

Recent work has pointed out that this efficiency-centered paradigm in robotics research risks overlooking the social and emotional ways people engage with robots~\citep{dobrosovestnova2022service, moniz2015robots, vishwakarma2024adoption}. In particular, domestic robots move through the home and share space with people, thus their role should be understood not just as functional tools but as part of the social contexts and interactions of everyday life~\citep{young2009toward, gao2025consumer}. Earlier studies on domestic robots have addressed their social dimensions, but often in a limited sense, emphasizing appearance~\citep{forlizzi2007robotic, forlizzi2006service} and conformity to social norms~\citep{young2009toward}. For example, researchers highlighted the importance of robots being aesthetically pleasing or designed to align with human expectations, since such cues can foster social acceptance~\citep{young2009toward,cohav2025looks} and signal that the robot should be treated as a social entity~\citep{forlizzi2007robotic, forlizzi2006service}. However, more research is needed to explore how robots can interact with people and build rapport in everyday situations.

To understand the social-emotional impact of domestic robots on users, it is important to consider their perceived robot social agency---the perception of a robot as a \textit{social other}~\citep{zhang2025balancing}, which is crucial for fostering trust~\citep{frazier2025relationship} and user acceptance~\citep{young2009toward}. Prior research suggests that for a robot to be experienced as having social agency, it must exhibit three qualities: interactivity~\citep{jackson2021theory} that enables bidirectional communication, autonomy~\citep{floridi2004morality} that signals independent decision-making, and adaptability~\citep{floridi2008method} that conveys human-like responsiveness~\citep{zhang2025balancing}. In a related line of research, studies have highlighted a robot’s social intelligence---its ability to interpret and respond to user signals---as a critical factor for its acceptance in daily life~\citep{young2009toward}. However, domestic robots remain limited in supporting interactive dialogue with users~\citep{mavridis2015review}, which can make their behavior seem unpredictable and thus less reliable in daily tasks~\citep{prescott2021are}.

In our study, we aim to address this gap by empowering a domestic robot with an LLM-based chatbot that could articulate its status, intentions, and underlying reasoning while responding to user feedback in real time (Fig. ~\ref{fig:chat_interface}). This design was intended to strengthen users’ perception of the robot as socially responsive and behaviorally adaptive, rather than to imply genuine autonomy or independent agency. In doing so, it enabled us to investigate the social-emotional impact of human–robot collaboration in household tasks, extending the robot’s role beyond a purely utilitarian device.

\subsection{Robots for Neurodivergent Individuals}
Research on robots designed for neurodivergent (ND) populations has primarily focused on social assistive robots that support autistic children by offering emotional support or promoting learning outcomes~\citep{kong2024codesigning, cabibihan2013why}. Much of this work takes place in therapeutic or educational settings, where ND children are often positioned as receivers of services and robots play the role of tutors or coaches~\citep{ricks2010trends, saleh2020robot}. For example, robots have been designed to help them improve emotion recognition~\citep{kulikovskiy2021can, li2025towards, marino2020outcomes}, social communication abilities~\citep{so2019who, cabibihan2013why, so2018using, ghiglino2025enhancing, scassellati2018improving, dubois2024people, kim2013social, raptopoulou2021human, clabaugh2019long}, or specific skills such as musical abilities~\citep{taheri2019teaching} and sign languages~\citep{axelsson2019participatory}.

This body of work is often situated in the broader robot-assisted therapy (RAT) paradigm in HRI~\citep{valentine2020systematic, huijnen2016mapping, valencia2019impact}. This paradigm has been criticized for treating the characteristics of ND individuals as deficits to be corrected, aiming to make them conform to neurotypical standards of behavior rather than respecting their individual autonomy~\citep{rizvi2024are}. This concern echoes recent HCI scholarship on ND communities, which notes that technologies are often designed from an NT-centered perspective that often overlooks ND individuals’ interests and desires~\citep{spiel2019agency}. In response, researchers have argued for developing technologies that foreground ND individuals’ agency by beginning with their interests, motivations, and sources of joy~\citep{spiel2019agency, spiel2021purpose}.

Emerging research has begun to explore this gap by centering ND individuals’ perspectives~\citep{hong2012socialmirror, lowy2023building} and investigating how they envision the potential roles for robots in their lives~\citep{maignan2024emotion, kong2024codesigning}. For example, Maignan et al. examined how ND and NT individuals responded to a robotic dog, finding that while both groups reacted most positively to the robot’s emotional expressions, ND users especially valued the robot’s responsiveness to their commands (e.g., \textit{``sit,''} or \textit{``come here''} )~\citep{maignan2024emotion}. Kong et al. conducted co-design studies that directly involved ND participants in developing everyday use cases for robots~\citep{kong2024codesigning}. Their findings revealed that ND users envisioned robots not only as practical domestic assistants, but also as socially intelligible partners capable of making their actions and intentions clear. Importantly, participants expressed a desire for robots that could explain their behaviors, as unclear actions often left them confused and uncertain how to respond. They also wanted robots to acknowledge commands with words, showing active listening, since such feedback made them feel recognized and supported~\citep{kong2024codesigning}.

Our work extends this line of research by moving beyond therapeutic and educational contexts to examine how ND young adults interact with a domestic robot while performing household tasks such as object search. By including an LLM-enabled chatbot interface in the robot, we created opportunities for them to engage with it not only as service recipients but also as active collaborators.

\subsection{Learning-by-Teaching in Human-Robot Collaboration}
In educational psychology, learning-by-teaching (LbT) describes how individuals deepen their knowledge and skills as well as foster cognitive or affective development by teaching others~\citep{rohrbeck2003peer}. Prior work in HRI using the LbT approach has primarily involved NT children and focused on academic tasks---such as mathematics ~\citep{pareto2022childrens}, handwriting~\citep{hood2015when}, and vocabulary~\citep{tanaka2012children}---where robots were often designed to make deliberate mistakes that prompted children to step in as teachers. For example, robots played a math card game where children needed to explain rules and strategies~\citep{pareto2022childrens}, produced handwriting errors on a tablet and asked for help~\citep{hood2015when}, or performed gestures inconsistent with vocabulary cards~\citep{tanaka2012children}. Through such interactions, children demonstrated both cognitive gains (e.g., metacognition and reflective thinking) and emotional benefits (e.g., heightened confidence, self-efficacy, and a stronger sense of responsibility)~\citep{chi2024interactive, hood2015when, tanaka2012children, pareto2022childrens}.e
 
This approach can be particularly meaningful for ND individuals, as existing robot research often frames them as passive recipients rather than as active users with agency~\citep{ricks2010trends, saleh2020robot}. Accordingly, some studies have begun to use the LbT approach with ND children, positioning them as teachers in academic activities. Jimenez et al. examined how ND children with potential developmental disabilities worked with a robot on math problems, assuming a teaching role whenever the robot requested help~\citep{jimenez2017collaborative}. Other work has investigated handwriting practice with children diagnosed with dysgraphia, in which participants taught the robot strategies to improve its handwriting~\citep{gargot2021it, lemaignan2016learning}. While these studies illustrate how the LbT principle can be adapted to ND contexts, it has largely been confined to educational and therapeutic domains for ND children. This leaves open questions about how LbT might extend to everyday tasks carried out together between ND young adults and domestic robots, especially as robots become increasingly integrated into daily life.

Our study addresses this gap by showing how LbT can be leveraged in everyday contexts with an LLM-powered domestic robot to foster richer forms of neurodiverse engagement. In this way, we highlight a pathway toward inclusive human-robot collaboration in which ND users are positioned not as passive recipients but as active agents who can shape and lead the interaction.

\section{Methods}
\subsection{Scenario} \label{sec:scenario}
As illustrated in Fig.~\ref{fig:setup}, we designed a home-like environment consisting of a living room and a kitchen to simulate an everyday scenario where participants collaborate with a domestic robot. Participants interacted with the robot through a chatbot interface, issuing natural language requests such as \texttt{``Can you find me an apple?''}. After receiving a request, the robot autonomously searched for the target object. The apple was placed in the kitchen---visible to the participant but occluded from the robot by a curtain separating the two areas. When participants perceived that the robot was uncertain or struggling, they could intervene by offering corrective feedback (e.g., inefficient exploration or revisiting the living room).

We chose the apple-finding task because zero-shot object navigation without a prior map (ObjectGoal~\citep{anderson2018evaluation}) is widely considered one of the most challenging problems in embodied AI, with state-of-the-art algorithms achieving only 40–50\% success in benchmark environments~\citep{yokoyama2024vlfm}. Prior work also shows that human–robot collaboration can help mitigate such performance limitations~\citep{cui2023no, dai2024think}, motivating our decision to incorporate a mechanism that allows users to influence the robot’s behavior. Accordingly, the system integrates user feedback in real time, enabling the robot to adapt its navigation decisions accordingly. 

\subsection{Chatbot Interface Designs for Dialogic Interaction} \label{sec:chat_interface}

To explore how ND and NT individuals may engage differently with domestic robots, we focused on two contrasting paradigms of human-robot collaboration: \textit{robots as interactive partners} versus \textit{robots as efficient tools}. Prior work has highlighted efficiency and utility as dominant framings in HRI~\citep{shiokawa2025beyond, hu2024general, lisondra2025embodied}, while also suggesting the importance of relational and dialogic engagement~\citep{young2009toward, gao2025consumer, kong2024codesigning}. Building on this rationale, we designed two distinct robot agents, \textbf{Interactive Agent (INT)} and \textbf{Wizard-of-Oz Agent (WOZ)}, as contrasting bundled system designs rather than as a controlled comparison of dialogic interaction alone. As summarized in Table~\ref{tab:design_comparison}, the two agents differ along multiple dimensions, including interaction turns, explanations, feedback opportunities as well as navigation behavior. These differences reflect each agent's overall design goal: INT is designed to maximize \textit{dialogic interaction} while compromising \textit{task efficiency} (Fig.~\ref{fig:chat_interface} and ~\ref{fig:int_routes}), whereas WOZ is designed to maximize \textit{task efficiency} while minimizing \textit{dialogic interaction} (Fig.~\ref{fig:chat_interface} and ~\ref{fig:woz_routes}).

\begin{table}[t]
  \centering
  \caption{Comparison of INT and WOZ design features.}
  \label{tab:agent-conditions}
  \small
  \renewcommand{\arraystretch}{1.3}
  \setlength{\tabcolsep}{14pt}
  \begin{threeparttable}
  \begin{tabular}{lcc}
    \toprule
                                     & \textbf{INT}    & \textbf{WOZ}    \\
    \midrule
    \textbf{Navigation Behavior\tnote{*}}         &                 &                 \\
    \quad Route Planning             & Exploratory     & Pre-computed    \\
    \quad Navigation Errors          & Occasional      & None by design  \\
    \midrule
    \textbf{Dialogic Interaction}    &                 &                 \\
    \quad Instruction Mode           & Supported       & Supported       \\
    \quad Autopilot Mode             & Explanatory     & Non-explanatory \\
    \quad Feedback Mode              & Supported       & Not supported   \\
    \quad Interaction Turns          & Multiple        & Single          \\
    \bottomrule
  \end{tabular}
  \begin{tablenotes}[flushleft]
    \footnotesize
    \item[*] See Figs.~3 and 4. Although the apple is located in the kitchen, INT
    explores the living room first and may revisit it, resulting in navigation
    errors, whereas WOZ follows a pre-computed route directly to the kitchen.
  \end{tablenotes}
  \end{threeparttable}
  \label{tab:design_comparison}
\end{table}

\subsubsection{INT: Conversational Interface.}
\begin{figure*}[t]
    \centering
    \includegraphics[width=\textwidth,trim={0cm 3cm 0cm 3cm},clip]{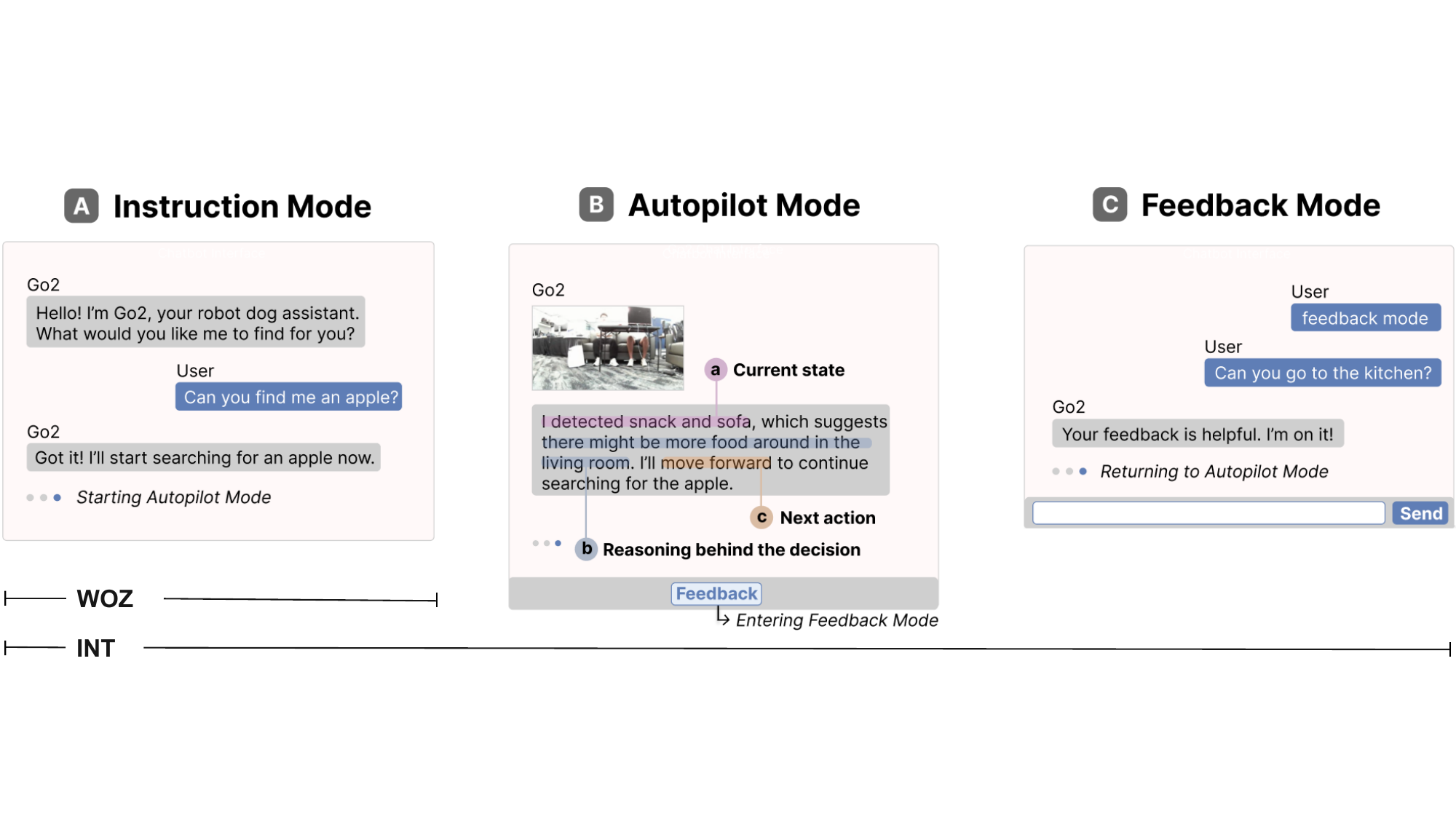}
    \Description{}
    \caption{Three modes of chatbot interface. The INT interface consists of three modes (\textit{Instruction, Autopilot,} and \textit{Feedback Mode}) while the WOZ interface runs only in \textit{Instruction Mode}. In Instruction Mode. (A), the agent greets the user, receives a simple request (e.g., \texttt{Can you find me an apple?}), and confirms the task. 
    In Autopilot Mode (B), the agent explains its decision-making process---describing its current state (a), how it relates to the task (b), and what action it will take next (c). A user can press \textbf{Feedback} button to enter Feedback Mode (C).
    In Feedback Mode, the user can intervene by asking questions or giving corrections, after which the agent adapts its behavior and then returns to Autopilot Mode.}
    \label{fig:chat_interface}
\end{figure*}

\begin{figure*}[t]
    \centering
    \includegraphics[width=\textwidth]{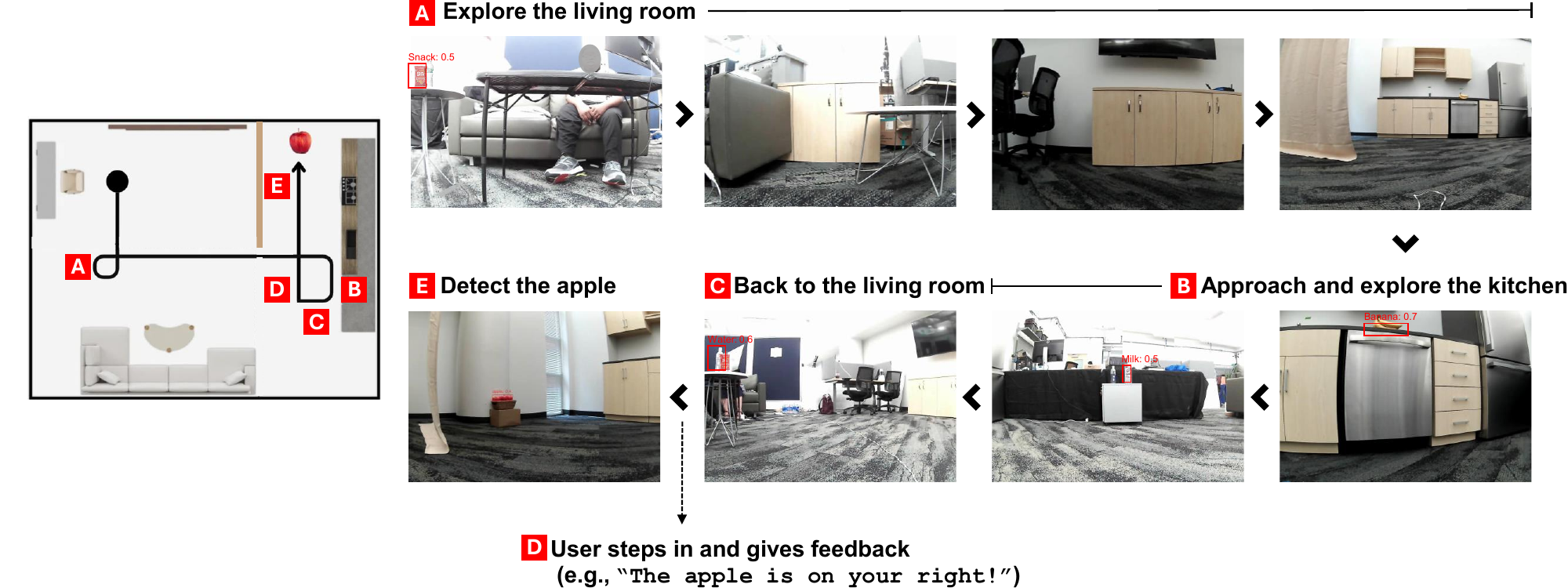}
    \Description{}
    \caption{An example navigation route of INT. The agent first scans the living room, rotating 360 degrees to search for the apple (A), and decides the most promising direction using its perception. It first turns toward the kitchen, and then approaches and explores the area (B). When the agent becomes confused and attempts to return to the living room (C), the user intervenes and provides feedback (e.g., \texttt{``The apple is on your right!''}) (D). With this guidance, the agent successfully detects the apple (E).}
    \label{fig:int_routes}
\end{figure*}

\begin{figure*}[t]
    \centering
    \includegraphics[width=\textwidth,trim={0cm 3.5cm 0cm 1.5cm},clip]{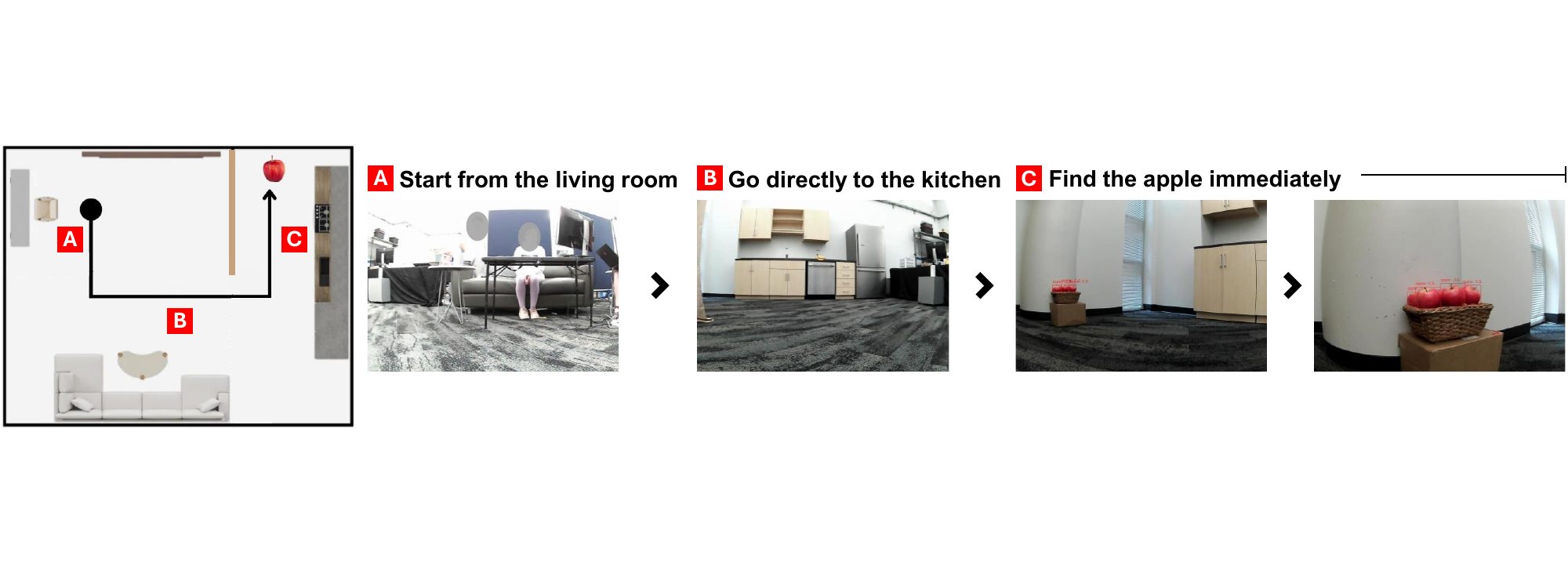}
    \Description{}
    \caption{The navigation route of WOZ. The agent begins the episode from the living room (A). Unlike INT, however, it goes directly to the kitchen without exploring the living room (B) and finds the apple immediately (C).}
    \label{fig:woz_routes}
\end{figure*}

INT is designed to support two-way dialogue through a chatbot interface (Fig.~\ref{fig:chat_interface}). The INT interface consists of three modes. In \textit{Instruction Mode} (Fig.~\ref{fig:chat_interface}-A), INT greets the participant with a short welcome message and asks what kind of help is needed. The user then requests it to find a target object (e.g., \texttt{an apple}). After confirming the request, the system initiates an autonomous search. 

In \textit{Autopilot Mode} (Fig.~\ref{fig:chat_interface}-B), the agent explains its reasoning alongside a real-time camera feed---describing what it perceives in the environment (Fig.~\ref{fig:chat_interface}-a), how these perceptions relate to the task (Fig.~\ref{fig:chat_interface}-b), and what action it plans to take next (Fig.~\ref{fig:chat_interface}-c). To ensure the user does not miss these explanations while focusing on the robot dog rather than the chatbot interface, the messages are also delivered through a synthesized voice via Text-to-Speech (TTS). This multimodal explanation is intended to make the agent’s reasoning transparent and interpretable, helping the user understand what the robot is doing and why.

At any point, the user can press the \textbf{Feedback} button (Fig.~\ref{fig:chat_interface}-B, bottom) to enter \textit{Feedback Mode} (Fig.~\ref{fig:chat_interface}-C). This allows the user to engage in dialogue with the agent by asking questions or providing corrections to guide its behavior. Drawing on prior work in interactive navigation tasks~\citep{dai2024think}, the system supports four types of feedback to structure user input:

\begin{itemize}
    \item \textit{Question}: asking about the robot’s state, reasoning, or plan (e.g., \texttt{What can you see now?} or \texttt{Why did you turn left?}).
    
    \item \textit{Action}: giving direct movement commands (e.g., \texttt{Move forward three steps} or \texttt{Turn around}).
    
    \item \textit{Environment}: referring to surrounding features such as landmarks, or spatial layout (e.g., \texttt{Go near the fridge} or \texttt{Check the kitchen area}).
    
    \item \textit{Target}: pointing to the desired goal object directly (e.g., \texttt{The apple is right behind you}).
\end{itemize}

The agent immediately incorporates this feedback and adapts its actions accordingly. Once feedback ends, the agent seamlessly returns to Autopilot Mode and continues the search. When the target is found, the agent provides a brief completion message (e.g., \texttt{I found the apple, so I'm stopping here}). As a result, these features enable multiple interaction turns between the user and the agent.

\subsubsection{WOZ: Non-conversational Interface.}
WOZ is designed to provide only minimal dialogue rather than full two-way interaction. Its interaction begins the same as Instruction Mode (Fig.~\ref{fig:chat_interface}-A) of the INT interface: the agent greets the user, receives a simple request, and confirms the task. However, once Instruction Mode ends, WOZ behaves differently: it lacks interaction features and thus provides neither explanations nor opportunities for user intervention. Instead, it searches autonomously in silence. When the target is found, the task concludes with WOZ delivering only a brief completion message, without additional rounds of interaction during task execution.

\subsection{System Implementations for ObjectGoal Navigation}

\subsubsection{INT: Fully Functional System.} \label{sec:int_system}
\begin{figure*}[t]
    \centering
    \includegraphics[width=\textwidth,trim={0cm 8cm 0cm 8cm},clip]{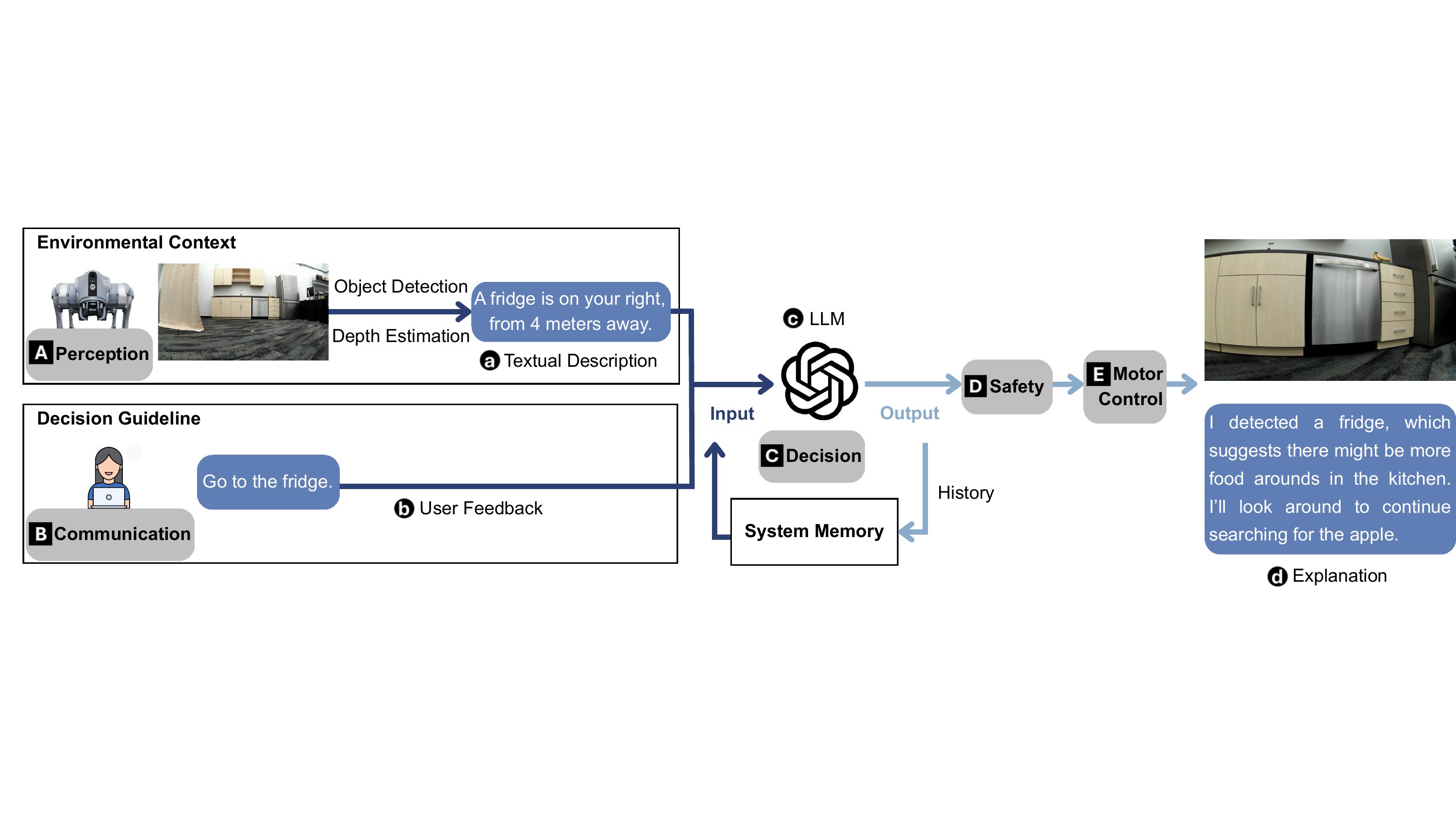}
    \Description{}
    \caption{The system flow of INT.
    The INT framework consists of five sequential modules: \textsc{Perception} (A) $\rightarrow$ \textsc{Communication} (B) $\rightarrow$ \textsc{Decision} (C) $\rightarrow$ \textsc{Safety} (D) $\rightarrow$ \textsc{Motor Control} (E).
    For instance, while scanning the living room, the robot looks toward the kitchen and generates a textual description (a) based on its visual detection. A user may intervene and give feedback (b), such as \texttt{Go to the fridge.} The LLM (c) combines these inputs and decides to move closer to the fridge. The agent then continues its search on its own, generating a structured explanation (d) of its visual snapshot.}
    \label{fig:int_system}
\end{figure*}

Our INT system is a fully functional framework for mapless, zero-shot object navigation~\citep{majumdar2022zson, zhou2023esc}, enabling the agent to find and approach targeted objects in unseen environments using only real-time perception. The system also supports a feedback feature that allows INT to integrate user input and adapt its navigation decisions accordingly~\citep{dai2024think}. For instance, as illustrated in Fig.~\ref{fig:int_system}, the agent may spot a fridge in the distance while scanning the living room and generate a textual description (Fig.~\ref{fig:int_system}-a) of the visual input. A user may intervene and provide feedback (Fig.~\ref{fig:int_system}-b), such as \texttt{Go to the fridge.} The LLM (Fig.~\ref{fig:int_system}-c) integrates these inputs to make an action decision, prompting INT to approach the fridge. The INT system then continues its search on its own, providing a visual snapshot and its structured explanation (Fig.~\ref{fig:int_system}-d) in the chat.

Our framework consists of five sequential modules to build the INT system (Fig.~\ref{fig:int_system}). The \textsc{Perception} (Fig.~\ref{fig:int_system}-A) module uses an RGB camera to detect salient objects with LangSAM~\citep{liu2023grounding, kirillov2023segment} and to estimate distances with ZoeDepth~\citep{bhat2023zoedepth}. The resulting information is formatted into textual descriptions (e.g., \textit{``You detected an apple right in front of you at a distance of 3.2 meters.''}). The \textsc{Communication} (Fig.~\ref{fig:int_system}-B) module manages user input, allowing participants to issue goals, ask questions, or provide guidance during the task (Section~\ref{sec:chat_interface}). Together, these perceptual descriptions and user instructions form the input to the LLM (GPT-4o~\citep{openai}). The LLM then serves as the core of the \textsc{Decision} (Fig.~\ref{fig:int_system}-C) module, interpreting these inputs and making context-aware reasoning and action plans. This is based on existing work~\citep{gonzalezarenas2023promptbook, singh2023progprompt, vemprala2023chatgpt, vemprala2023grid, dai2024think} on prompt engineering for LLM-based robotic control to design a framework with four key components, each motivated by prior literature.

\begin{itemize}
    \item \textit{Environment Context} (Fig.~\ref{fig:int_system}, top-left): provides the LLM with grounding information about the agent’s surroundings---such as spatial configuration and object locations---as well as a description of the given mission, as recommended in prior work~\citep{gonzalezarenas2023promptbook, vemprala2023chatgpt}.
    
    \item \textit{Decision Guideline} (Fig.~\ref{fig:int_system}, bottom-left): translates perceptual input and user feedback into goal-directed actions through conditional logic and navigation heuristics. We expect LLM to make action decisions based on object visibility, spatial relationships, and task progression~\citep{gonzalezarenas2023promptbook, singh2023progprompt, vemprala2023chatgpt}.
  
    \item \textit{System Memory} (Fig.~\ref{fig:int_system}, bottom-middle): keeps a running record of detected objects, spatial estimates, past LLM outputs, and dialogue history as indicated in ~\citep{dai2024think}, supporting contextual reasoning over time.
    
    \item \textit{Response Structure}: standardizes each LLM output so that it always contains an action plan, the rationale behind it, and the agent’s updated position and orientation, similar to structured model outputs~\citep{openai}.
\end{itemize}

The \textsc{Safety} (Fig.~\ref{fig:int_system}-D) module validates each action plan determined by the LLM by checking for potential collisions with LiDAR-based filters and applying corrective adjustments if needed before execution. This safeguard~\cite{kim2023transforming} is necessary because perception and reasoning can fail---for example, through misrecognition or occlusion~\citep{miller2022whats}---and it ensures that the agent stays within safe regions and avoids collisions. Finally, the \textsc{Motor Control} (Fig.~\ref{fig:int_system}-E) module translates validated plans into high-level commands such as \texttt{MOVE FORWARD}, \texttt{TURN LEFT}, \texttt{TURN RIGHT}, or \texttt{STOP}. Then, the robot’s vendor-provided locomotion controller carries out the plan as physical actions. This completes the LLM-based decision pipeline, enabling human–robot collaboration in object-goal navigation in the real world.

\subsubsection{WOZ: Pre-Computed System.} 
Our WOZ system is designed to maximize \textit{task efficiency}. To demonstrate high efficiency, WOZ follows a pre-computed path to complete a given task (i.e., finding an apple) instead of relying on autonomous exploration based on LLM's real-time reasoning. Specifically, a researcher measures the study environment (Fig.~\ref{fig:setup}) in advance, calculating the minimal number of steps and precise distances required to reach the target object (i.e., apple). Based on these measurements, WOZ is programmed with an optimized sequence of actions, enabling it to reach the goal in the most efficient manner.

\subsection{Participants}
Our study was approved by the Institutional Review Board at Georgia Institute of Technology (Protocol \#: IRB2025-468). As shown in Table.~\ref{tab:participants}, we recruited ten ND participants (D1–D10; 5 male, 5 female) through an Inclusive Post-Secondary Education (IPSE) program that offers educational opportunities for students with intellectual and developmental disabilities (IDD). Since admission to this program requires a documented IDD diagnosis, all ND participants in our study had IDD. We also recruited eleven NT participants (T1–T11; 5 male, 6 female) through advertisements posted on university-affiliated online communities. Participants were young adults, with ages ranging from 19 to 33 in the ND (M = 25.2, SD = 4.2) and NT (M = 24.5, SD = 3.1) groups, showing comparable distributions. Among ND participants, half of them (5 of 10) reported prior experience with robotic devices, whereas four of the eleven NT participants reported such experience. Each participant received a \$30 online gift card or cash as compensation for their time based on their preference.

\begin{table*}[t]
\caption{Summary of study participants.}
\label{tab:participants}
\centering

\begin{minipage}[t]{0.48\textwidth}
\vspace{0pt}%
\centering
\begin{tabular}{cccc}
\hline
\multicolumn{4}{l}{ND Participants} \\
\hline
Code & Gender & Age & \begin{tabular}[c]{@{}c@{}}Prior Experience\\w/ Robots\end{tabular} \\
\hline
D1  & Male   & 21 & No  \\
D2  & Female & 22 & Yes \\
D3  & Male   & 21 & No  \\
D4  & Male   & 26 & Yes \\
D5  & Female & 33 & No  \\
D6  & Female & 21 & No  \\
D7  & Male   & 25 & Yes \\
D8  & Female & 31 & Yes \\
D9  & Female & 27 & No  \\
D10 & Male   & 25 & Yes \\
\hline
\end{tabular}
\end{minipage}
\hfill
\begin{minipage}[t]{0.48\textwidth}
\vspace{0pt}%
\centering
\begin{tabular}{cccc}
\hline
\multicolumn{4}{l}{NT Participants} \\
\hline
Code & Gender & Age & \begin{tabular}[c]{@{}c@{}}Prior Experience\\w/ Robots\end{tabular} \\
\hline
T1  & Female & 24 & No  \\
T2  & Female & 23 & No  \\
T3  & Male   & 29 & No  \\
T4  & Female & 25 & Yes \\
T5  & Male   & 26 & No  \\
T6  & Male   & 27 & Yes \\
T7  & Female & 28 & No  \\
T8  & Female & 26 & No  \\
T9  & Male   & 21 & Yes \\
T10 & Female & 19 & No  \\
T11 & Male   & 22 & Yes \\
\hline
\end{tabular}
\end{minipage}

\end{table*}

\subsection{Study Procedure} 
We employed a within-subjects design in which each participant interacted with two robot agents (WOZ and INT), with the order randomized to control for order effects. Each participant attended an in-person session of about one hour in a mock home environment on a university campus. Prior to the session, participants provided informed consent, authorizing audio and video recording, and were briefed on the study’s motivation and objectives. The study comprised three sessions: a tutorial, interactions with the two agents, and an interview.

\subsubsection{Tutorial.} 
The study began with a tutorial, including presentation materials and demo videos 
(refer to our Supplemental File), that introduced the study scenario (Fig.~\ref{fig:setup}), 
procedures, and chatbot interfaces (Figs.~\ref{fig:chat_interface}). The tutorial also explained the object-finding task, including the types of objects the robot could recognize and the locations in which they might appear. In addition, participants were briefed on the task rationale: the robot operates without a prior map and with limited perceptual capabilities (e.g., a narrow field of view), which may cause it to struggle during navigation. This context helped participants understand why their corrective feedback would be both expected and valuable in a human–robot collaboration setting. Importantly, they were told that both agents were powered by an LLM to decide on their actions, but only one of them (INT) provided explanations and allowed participants to give feedback. The fact that the other agent (WOZ) had been pre-programmed to follow an optimal path was withheld until the debriefing at the end of the study. To ensure accessibility, especially for ND participants, the tutorial emphasized visual materials over text-based explanations, providing step-by-step demonstrations and clear examples (refer to our Supplemental File). The researcher administered a short verbal quiz to ND participants on key aspects of the chatbot interface---such as how to enter Feedback Mode and the types of feedback available---to verify their readiness, while NT participants' understanding was verified through verbal confirmation.

\subsubsection{Interaction–Survey Pairs}~\label{sec:interaction_survey_pairs}
Participants interacted with two distinct agents: dialogic interaction-driven INT and task efficiency-driven WOZ. After each interaction, participants completed a survey evaluating each agent by responding to four 10-point Likert-scale items adapted from the Trust Perception Scale for Human-Robot Interaction (TPS-HRI)~\citep{schaefer2016trustscale}---the most widely used standardized trust measures in HRI~\citep{campagna2025trust}. As listed in the Appendix~\ref{sec:survey}, two items assessed the Relationship score (R-score) and the remaining two assessed the Performance score (P-score). The R-score captures participants’ satisfaction with the agent’s dialogic interaction, such as their confidence on understanding of the agent's behavior and the usefulness of the information from the agent. The P-score reflects their evaluations of the agent’s task efficiency, such as how dependable and successful the agent's task execution is. 

During the interaction with INT, participants received a reference sheet (refer to our Supplemental File) which summarizes the four types of feedback (Section~\ref{sec:chat_interface}) they had been instructed on during the tutorial session. To ensure accessibility and reduce cognitive load for ND participants, we implemented two accommodations. First, when an ND participant signaled that they wanted to give feedback to INT, a researcher pressed the \textbf{Feedback} button (at the bottom in Fig.~\ref{fig:chat_interface}-B) on their behalf and typed their feedback verbatim~\citep{nicolaidis2019aaspire}. Second, during the survey, a researcher read each question aloud, and the ND participant provided their responses verbally. 

\subsubsection{Interviews.}
After interacting with both agents, participants took part in a semi-structured interview designed to explore their overall experience, agent preferences, and impressions of INT’s explanation and feedback features. They were also invited to suggest improvements for INT. Example questions included: \textit{``Which agent did you prefer, and why?''}, \textit{``What did you think about the explanation feature?''}, and \textit{``How did you feel when providing feedback to the INT?''}

\subsection{Data Analysis}
For quantitative data, we tested normality using the Shapiro-Wilk test ~\citep{shapiro1965anova} and determined non-parametric tests were appropriate for all measures. Therefore, Mann–Whitney U tests were employed for ND–NT comparisons of all continuous variables from the survey and the chatbot-generated system logs, while Wilcoxon signed-rank tests were used for INT–WOZ comparisons within each participant group. One-sided Fisher’s exact tests were applied to contingency tables of categorical variables (i.e., participant counts for robot-as-partner perceptions and agent preferences) to assess ND–NT group differences. Effect sizes were reported with 95\% confidence intervals (CIs). For Mann--Whitney U and Wilcoxon signed-rank tests, we used the correlation coefficient $r = Z/\sqrt{N}$~\citep{rosenthal1991meta}. Its 95\% CI was estimated by percentile bootstrapping: we created 5,000 resampled datasets by redrawing participants with replacement (separately within the ND and NT groups for Mann--Whitney U tests, and keeping each participant's INT and WOZ scores together for Wilcoxon signed-rank tests), recomputed $r$ for each, and used the middle 95\% of the resampled $r$ values as the CI. For Fisher's exact tests, we used odds ratios (ORs) with exact CIs. As illustrated in Appendix~\ref{sec:timeline}, the chatbot system logs included participants’ task duration, mode transitions (Instruction, Autopilot, Feedback Mode), and types of feedback. This enabled us to compare the interaction patterns between the two user groups. Additionally, we conducted a post-hoc robustness check to examine whether the within-subjects randomization controlled for order effects. We compared all outcome measures in Fig.~\ref{fig:survey} and ~\ref{fig:int_patterns} between two order conditions---INT first (ND n=5, NT n=6) and WOZ first (ND n=5, NT n=5)---for each ND and NT participant group. No significant order effects were detected for either group (all p > .05; see Appendix~\ref{sec:order_effect}). Fisher's Exact Tests were used for categorical measures and Mann-Whitney U Tests for continuous and count measures.

For the qualitative analysis, all interviews were transcribed using Microsoft Teams and Otter.ai~\citep{otterai}. We then employed thematic analysis~\citep{braun2006thematic}, with two researchers independently conducting open coding of the interviews at the utterance level, assigning one to three codes per quote. Common themes included how participants perceived the robot (tool vs. social partner), their interaction styles (efficiency-oriented vs. relational-oriented) and motives (practical utility vs. teaching engagement), socio-emotional outcomes (self-efficacy, companionship, agency), and Theory-of-Mind attribution (Experience, Agency). The refined codebook was developed through consensus between the two coders and then shared with the broader research team for review and feedback to ensure alignment on the coding approach. These themes are interpretive labels derived from our coding rather than constructs measured with validated instruments. Our analysis focused on comparing how ND and NT participants differed in their interaction with domestic robots. The identified overarching themes are presented in the results section.

\section{Results}~\label{sec:results}
We found that ND and NT participants exhibited differences in how they perceived and interacted with the robot. 

\begin{figure*}[t]
    \centering
    \includegraphics[width=\textwidth]{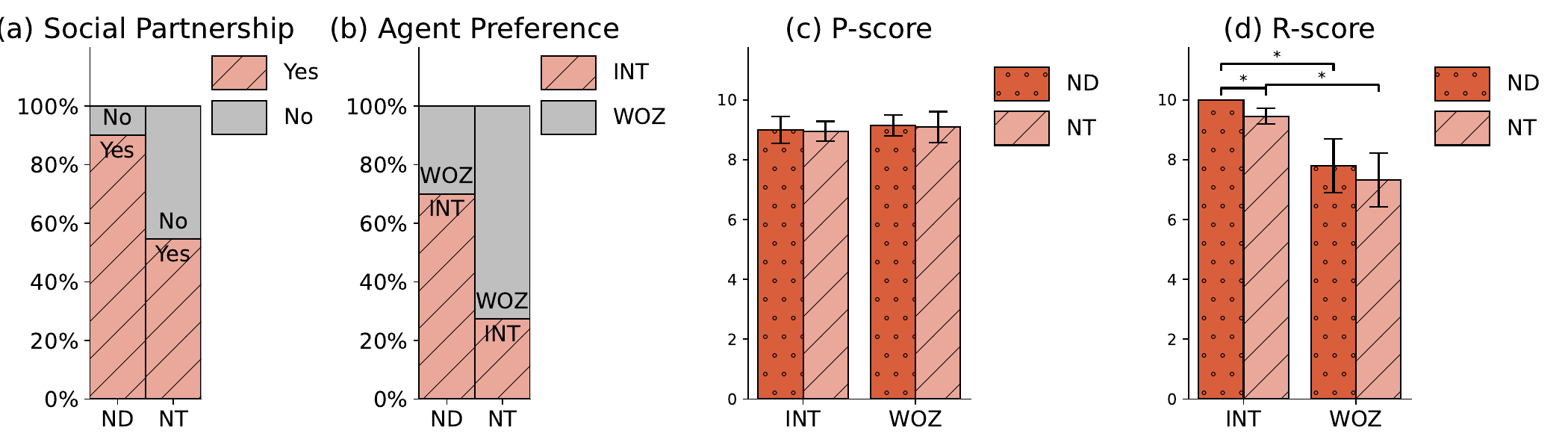}
    \Description{}
    \caption{Bar charts of survey and interaction evaluation results.
    ND participants tended to (a) view the robot as a social partner and (b) prefer INT over WOZ more than NT participants.
    (c) Both groups perceived no significant difference in task performance between the two agents.
    (d) INT was viewed as more communicative and interactive than WOZ across both ND and NT groups, and ND participants valued INT's design as a whole significantly more than NT participants did. Error bar represents the standard error;  * denotes $p<.05$.
    }
    \label{fig:survey}
\end{figure*}

As illustrated in Fig.~\ref{fig:survey}-a, ND participants tended to perceive the robot as a potential social partner more than NT participants (ND 9 of 10, 90\%; NT 6 of 11, 55\%; Fisher’s Exact Test, one-sided, p = 0.094, OR = 6.81, 95\% CI [0.56, 393.20]). As summarized in Appendix~\ref{sec:robot_character}, among the 9 ND participants with this social view, 6 perceived the robot as a Teachable Social Partner (e.g., kid, baby, or dog you have to train) while 3 viewed it as a General Social Partner (e.g., friend or companion) without a teaching-oriented mindset. For example, D8 who described the robot as \textit{``kind of like a baby,''} noted, \textit{``That's why I want it to a bit learn by talk to see how much a robot can absorb.''} In contrast, about half of NT participants (45\%, 5 of 11) described the robot solely as a functional tool, favoring minimal user intervention and maximized task efficiency. T3 explained, \textit{``Tools should make life easier, not harder, right?''}---reflecting his view of the robot as a practical device. 

Below, we explain these differences in detail. Section~\ref{sec:result_teaching} shows that ND participants engaged in more active feedback patterns, reflecting a teaching-oriented mindset, than NT participants. Section~\ref{sec:result_scaffolding} explains how this mindset manifested through scaffolding-based strategies. Finally, Section~\ref{sec:result_benefit} highlights the resulting social-emotional benefits, including self-efficacy and companionship.

\subsection{ND's Active Engagement with a Teaching-oriented Mindset} \label{sec:result_teaching}
\begin{figure*}[t]
    \centering
    \includegraphics[width=\textwidth]{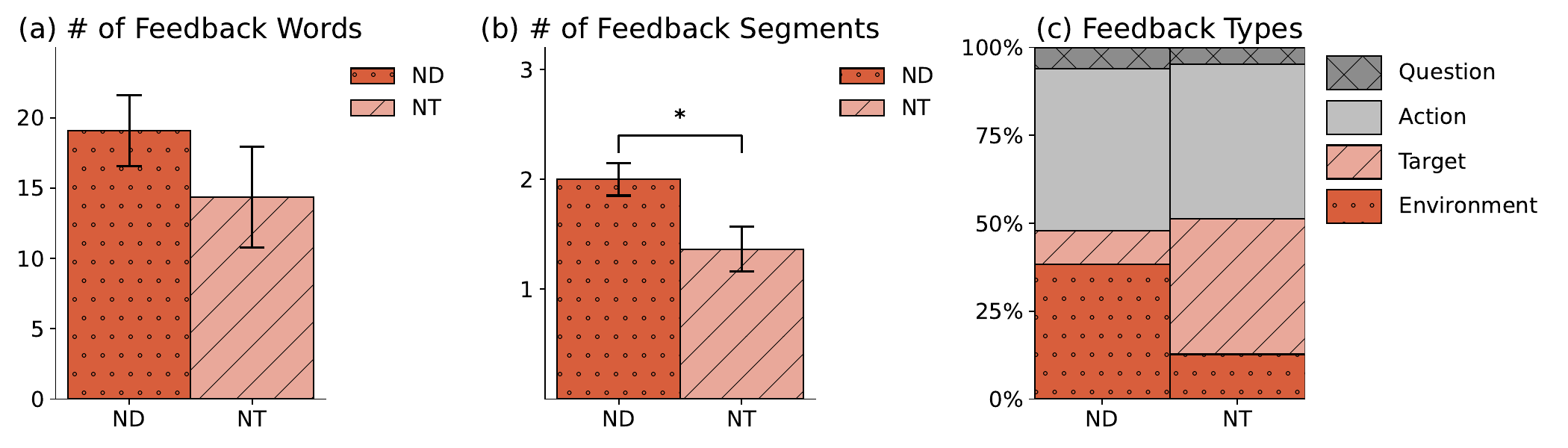}
    \Description{}
    \caption{Interaction behavior patterns.
    (a) ND participants tended to give more elaborate feedback than NT participants, using more words overall. Feedback word count denotes the total number of words each participant used when giving feedback.
    (b) ND participants intervened more frequently during interaction with INT than NT. 
    A feedback segment denotes each continuous interval during which INT was in Feedback Mode (See Appendix~\ref{sec:timeline}).
    (c) Each category’s proportion represents the likelihood that a participant of the given group gave that type of feedback. ND tended to use more environment-based feedback (nudging via surrounding objects) while NT tended to use more target-based feedback (specifying the goal object’s location). Both groups made comparable use of Question-type feedback (asking about the robot's current state) and Action-type feedback (giving direct movement instructions). Error bar represents the standard error; * denotes $p<.05$.
    }
    \label{fig:int_patterns}
\end{figure*}

In our sample, ND participants tended to prefer INT over WOZ more than NT participants did (Fig.~\ref{fig:survey}-b; ND 70\%; NT 27\%; Fisher’s Exact Test, one-sided, p = 0.063, OR = 5.63, 95\% CI [0.70, 62.08]). When ND participants interacted with INT, they tended to give more elaborate feedback than NT participants, using more words overall (Fig.~\ref{fig:int_patterns}-a; ND: M = 19.10, SD = 7.98; NT: M = 14.36, SD = 11.91, p = 0.09, r = 0.38, 95\% CI [-0.02, 0.73]). They also provided feedback significantly more often than NT participants (p = 0.016, r = 0.54, 95\% CI [0.13, 0.89]). As illustrated in Fig.~\ref{fig:int_patterns}-b, ND participants typically intervened about twice during interactions with INT (M = 2.00; SD = 0.47), compared to just over one time for NT participants (M = 1.36; SD = 0.67). One of the ND participants, D10 explained the reason for providing frequent feedback, reflecting a teaching-oriented mindset: \textit{``I suggest it [INT] should just keep playing with you until it can clearly understand your direction. [...] So the more directions that you can give it, it should eventually catch on and it should learn from the mistakes.''} In contrast, NT participants often preferred minimal interaction, explaining interventions as an inconvenience. As T3 explained, \textit{``I don't want to work for my tools. [...] But I did have to intervene, and maybe that bothered me a little bit. [...] I don't want to micromanage my tools.''}

On average, INT took nearly three times longer to complete the task than WOZ for both ND (INT: M = 302.10, SD = 102.68; WOZ: M = 97.30, SD = 31.41 seconds; p = .002, r = 0.89) and NT participants (INT: M = 248.91, SD = 65.11; WOZ: M = 90.73, SD = 8.68 seconds; p = .001, r = 0.88)\footnote{CIs could not be estimated because all participants took longer with INT than with WOZ, so every bootstrap resample yielded the same r.}. However, the P-score results in Fig.~\ref{fig:survey}-c indicate that both ND and NT groups perceived no significant difference in task performance between the two agents: ND (INT: M = 9.0, SD = 1.43; WOZ: M = 9.15, SD = 1.13; p = 0.750, r = -0.22, 95\% CI [-0.84, 0.39]) and NT (INT: M = 8.95, SD = 1.11; WOZ: M = 9.09, SD = 1.73; p = 0.508, r = -0.21, 95\% CI [-0.80, 0.37]). On the other hand, the R-score results in Fig.~\ref{fig:survey}-d show that INT was viewed as more communicative and interactive than WOZ across both groups: ND (INT: M = 10.0, SD = 0.0; WOZ: M = 7.80, SD = 2.83; p = 0.016, r = 0.76, 95\% CI [0.58, 0.89]) and NT (INT: M = 9.45, SD = 0.88; WOZ: M = 7.32, SD = 2.99; p = 0.027, r = 0.66, 95\% CI [0.27, 0.89]). Notably, ND participants showed significantly higher R-scores for INT than NT participants (p = 0.045, r = 0.45, 95\% CI [0.21, 0.65]). This suggests that they valued INT's overall design---greater dialogic interaction with less efficient navigation behavior---more than NT participants. D2 explained, for example, \textit{``(In feedback mode) my brain has switched to it being a (real) dog and you command a dog. [...] Now, we can be friends because it [INT] can talk.''} In contrast, NT participants took a more pragmatic, low-maintenance stance. For instance, T5 noted that the robot's social capabilities were unnecessary in this practical scenario, where what really mattered was \textit{``efficiency and speed''} in \textit{``just getting the job done.''} This contrast illustrates that while ND participants valued opportunities for interaction and feedback, NT participants prioritized efficiency and minimal effort.

To contextualize these interaction patterns, we assessed the reliability of the INT system during the study. Object misrecognitions were rare (1.2\%, 3 of 247 observations), with the robot occasionally confusing visually similar objects such as a banana and an apple. However, these errors did not lead to unsafe behaviors because each LLM-generated action plan was validated through the Safety module (Section~\ref{sec:int_system}) before execution.

We also examined the temporal pattern of dialogic interaction by analyzing feedback timing, response contingency, and LLM latency. First, the interaction timelines (Appendix~\ref{sec:timeline}) show that participants' feedback was concentrated around a few recurring navigational failures where the robot seemed confused. For example, the two most frequent were when the robot searched the wrong side of the kitchen (ND: 55\%; NT: 40\%) and when it wandered in the living room (ND: 20\%; NT: 33\%). These feedback timing patterns indicate that participants engaged the robot interactively by monitoring its behavior and intervening when it was most needed. Second, regarding response contingency, 95.2\% (60 out of 63 instances) of user feedback resulted in the intended change in robot behavior, while the remaining 4.8\% (3 out of  63 instances) resulted in robot’s execution failure due to LLM misinterpretation or localization errors. This suggests that the robot was reliably responsive and behaviorally adaptive to user input. Lastly, LLM response latency averaged 7.2 seconds (SD = 1.25) from user input to robot response---a moderate delay that prior work suggests can function as a signal of thoughtfulness~\citep{tan2026impact}, potentially supporting users' perception of the robot's autonomy.

\subsection{Theory-of-Mind Attribution in ND's Teaching Behaviors} \label{sec:result_tom}

Building on ND participants' tendency to view the robot as a social partner (Fig.~\ref{fig:survey}-a), we further examined whether they attributed intentionality to it. Following prior HRI work, we defined Theory-of-Mind (ToM) attribution as 
requiring both dimensions of mind perception~\cite{gray2007dimensions}: 
\textit{Experience} (e.g., feeling, sensation) and 
\textit{Agency} (e.g., learning, intentional action). As shown in Table~\ref{tab:tom_yes}, five of ten ND participants attributed both dimensions to the robot, compared with two of eleven NT participants. A complete participant-level breakdown is provided in Appendix~\ref{sec:app_tom}.

ND participants who showed signs of ToM attribution described the robot as having both feelings and its own thoughts. D1, for example, said, \textit{``Robots can also probably have feelings about itself''} and, as the robot approached him on the sofa, added that \textit{``It might get excited and come toward me.''} D4 attributed independent thinking to the robot, noting that \textit{``(It) can do it by itself, without me jumping in feedback mode and think of anything by itself.''} In contrast, NT participants typically described their feedback as a form of control rather than as teaching a robot they perceived as having mind-like qualities. T11, for example, compared his engagement to \textit{``feedback control,''} explaining that \textit{``when it's wrong, [\dots] I can reduce that error.''}

\begin{table}[h]
\centering
\caption{Quotes on Experience and Agency from participants who exhibited signs of Theory-of-Mind attribution toward the robot.}
\label{tab:tom_yes}
\setlength{\tabcolsep}{4pt}
\renewcommand{\arraystretch}{1.15}
\begin{tabularx}{\textwidth}{@{}>{\centering\arraybackslash}p{2.5em} >{\centering\arraybackslash}p{2.5em} L L@{}}
\toprule
\textbf{Group} & \textbf{Code} & \textbf{Experience Attribution} & \textbf{Agency Attribution} \\
\midrule
ND & D1  & \textit{``Robots can also probably \textbf{have feelings} about itself.'' ``I think it might \textbf{get excited}.''} & \textit{``Encouragement [\ldots] was helpful. It could \textbf{understand} a little bit more.''} \\
   & D4  & \textit{``You can be friends with the robot. Because you don't want the robot to \textbf{be alone}.''} & \textit{``(It) can do it \textbf{by itself}, without me jumping in feedback mode and think of anything by itself.''} \\
   & D5  & \textit{``Buzz could be like a friend to me. We can \textbf{comfort} each other when one is \textbf{sad}.''} & \textit{``When it went the wrong way, it was kind of \textbf{learning}.''} \\
   & D8  & \textit{``My auntie mode came in. [\ldots] I would want to make sure that it wouldn't \textbf{get hurt}. Like the safety.''} & \textit{``It's kind of like a baby. That's why I want it to \textbf{learn} by talk to see how much a robot can absorb.''} \\
   & D10 & \textit{``The robot can be something that you can be friends with. [\ldots] It can start to \textbf{have feelings}.''} & \textit{``It's trying to act like a normal dog, \textbf{trying to play} more. It wants you to have fun.'' ``It's \textbf{learning} from you.''} \\
\midrule
NT & T6  & \textit{``It was like a four year old. [\ldots] I want to give it encouragement. I don't want it to \textbf{feel bad} because it's learning.''} & \textit{``I want him to \textbf{explore on his own}. I'm not gonna give you the answer. That's exactly how the teachers are in school.''} \\
   & T10 & \textit{``It was like, acting like, interacting with a real animal. [\ldots] The third one (INT) was the most \textbf{emotionally connected}.''} & \textit{``This thing was like learning actively.'' ``The robot is (doing) kind of like its \textbf{own independent thing}.''} \\
\bottomrule
\end{tabularx}
\end{table}

\subsection{Teaching Strategies in ND-Robot Interaction} \label{sec:result_scaffolding}
In this section, we report the distinct interaction patterns that ND participants showed when interacting with INT. Interestingly, these patterns align with teaching strategies described in the scaffolding framework from educational psychology, illustrating how teachers support learners solve complex problems in a gradual manner~\citep{wood1976role, hogan1997scaffolding}. Below, we present our observations in relation to each of the strategies defined in the framework.

\subsubsection{Capability Exploration as an Initial Teaching Strategy.} 
Prior work emphasizes that scaffolding should begin with an assessment of the learner’s existing knowledge or skills~\citep{hogan1997scaffolding}. Similarly, at the start of their interactions with INT, many ND participants chose to explore the robot’s abilities rather than providing direct commands such as \texttt{find an apple} which was more common among NT participants. Eight of the ten ND participants began by asking the robot to locate other objects (e.g., a Wi-Fi router) as a way of testing its capabilities. They explained that this strategy helped them understand what the robot could and could not do before providing more targeted instructions. For example, D3 asked INT to jump onto a table because he was \textit{``in a 'Let's test its capabilities' mode,''} explaining, \textit{``At first, I would want to know how much it [INT] is able to do [...] and then (I would know) what I need to program it over time.''} In the middle of his INT session, he also asked INT, \textit{``Do you see a banana?''} when it turned towards the kitchen. He said that this question was another way of \textit{``testing its capabilities''} to check whether the robot could recognize the objects or not.

\subsubsection{Reducing Task Complexity through Step-by-Step Instruction.} 
Reducing task complexity---simplifying a complex problem into smaller, manageable steps to support the learner’s progress---is one of the important scaffolding strategies~\citep{wood1976role}. We observed this approach among several ND participants during their interactions with INT. Although many of them initially gave multi-step commands, when the robot failed to understand, they provided single-step instructions, aiming to make their guidance easier for the robot to follow. For example, D2 asked INT to \texttt{face the banana and then turn to the left side to find the apple}. However, the robot only followed the first part of the command and stopped after facing the banana. Reflecting on this, D2 compared the experience to tutoring children:\textit{``I worried that I gave it too many directions. Like the kids I have worked with, if they are given too many commands, they get frustrated because they can’t do everything at once.''} She then adapted her strategy, breaking instructions down into simpler single-step commands such as \texttt{a banana} or \texttt{turn right again}. By contrast, such reflective adaptation was not observed among NT participants. Most NT users treated the robot primarily as a tool to complete the task as efficiently as possible, offering only minimal, goal-directed feedback. For instance, T3 preferred WOZ because, as he explained \textit{``[I] gave one command and did not (need to) do anything.''}

\subsubsection{Using the Environment as a Teaching Tool.} 
The scaffolding framework emphasizes the importance of teachers directing learners’ attention to the critical aspects of a task or environment that are essential for problem-solving~\citep{wood1976role, hogan1997scaffolding}. Rather than providing direct solutions, teachers should highlight contextual cues that guide learners toward discovery and independent problem-solving. We observed this strategy among ND participants, who frequently guided INT through indirect hints and environmental cues rather than directly specifying the apple’s location. As shown in  Fig.~\ref{fig:int_patterns}-c, compared to NT, ND used more environment-based feedback, which means mentioning surrounding objects in the feedback (ND 38.3\%; NT 12.7\%; p = 0.055, r = 0.43, 95\% CI [0.02, 0.79]).\footnote{The percentile CIs for environment- and target-based feedback narrowly exclude zero even though the corresponding Mann--Whitney U tests were not significant, because the CIs are computed separately from the tests and percentile bootstrap intervals tend to be too narrow in small samples~\citep{efron1993introduction}. As a robustness check, bias-corrected and accelerated (BCa) bootstrap intervals, which adjust for bias and skewness, include zero for both (environment-based: [-0.05, 0.74]; target-based: [-0.71, 0.02]).} For example, D6 gave indirect feedback using environmental cues, such as \texttt{go near the kitchen because it will not be near a sofa}. She explained that giving this feedback to \textit{``help it [INT] learn.''} Similarly, D7 guided the robot by setting intermediate milestones. Before directly asking the robot to locate the apple, D7 asked the robot to look for a \texttt{milk carton} or \texttt{banana} first.

In contrast, as shown in Fig.~\ref{fig:int_patterns}-c, NT participants more often used target-based feedback, directly specifying the goal’s location (ND 9.4\%; NT 38.5\%; p = 0.061, r = -0.42, 95\% CI [-0.73, -0.04]).\footnotemark[\value{footnote}] This approach reflects a more task-focused orientation of NT participants, prioritizing efficiency. For example, T8 intervened with a target-based command after finding the robot’s autonomous exploration too slow: \textit{``I thought that the distance of it [INT] exploring (itself) would take much, much longer, so that's why I gave it the feedback.''}

\subsection{Social-emotional Benefits of Teaching-oriented Mindset} \label{sec:result_benefit}
Building on these patterns of active engagement (Section~\ref{sec:result_teaching}) and scaffolding-based teaching strategies (Section~\ref{sec:result_scaffolding}), we found that ND participants often experienced socio-emotional benefits of self-efficacy and companionship, unlike NT participants, who emphasized control and efficiency.

\subsubsection{Self-efficacy through Being Heard.}
Seven of ten ND participants reported a sense of \textit{being heard and seen} when the robot responded to their instruction (compared with 3 of 11 NT participants). For instance, D3 described the most rewarding moment as, \textit{``I could give it [INT] more feedback and it listened. It was not like a one-sided answer.''} Similarly, D9 described a sense of perceived understanding: \textit{``It [The interactivity] makes a difference. I just feel like our brains are compatible because it can help me and I can help it.''} These descriptions reflect ND participants' subjective perceptions about their interactions with the robot rather than implying that the robot genuinely comprehends or learns from their input.

Building on this sense of being acknowledged, ND participants often interpreted the robot’s responsiveness as confirmation that they were effective teachers. For example, D8 highlighted her sense of efficacy and pride in redirecting INT with his feedback when it got confused: \textit{``Since every time I'm directing you, it exactly works better!''} Likewise, D7 felt proud of how he adapted his feedback strategy. In his second agent session, he made his instructions more specific than before, saying \texttt{Can you find me an apple in the kitchen?}

In contrast, NT participants emphasized keeping control and limiting the robot’s autonomy. T2, for example, resisted the idea of a robot acting independently: \textit{``I feel like there's something a little dystopian about it. [...] I like feeling like I'm the one controlling it, as opposed to it having a mind of its own.''} Similarly, T11 described feeling more comfortable when she retained control over the robot: \textit{``I had the freedom to direct it [INT]. [...] I feel more safe and more comfortable in that I still hold some of the power to intervene.''}

\subsubsection{Companionship through Emotional Connection.}
ND participants often framed the robot as a companion capable of mutual emotional support, rather than merely a functional tool. Notably, three ND participants expressed a desire to give the robot a name, which did not occur among NT participants. For example, D5 gave the robot a name, calling it \textit{``Buzz,''} and imagined it as a close friend: \textit{``Buzz could be like a friend to me. [...] (We can) comfort each other when one is sad.''} Similarly, D8 described moments of caring for the robot. She noted that she went into an \textit{``auntie mode,''} worrying it might get hurt when INT made a wrong turn and nearly bumped into a table.

By contrast, such emotional bonds were rarely observed among NT participants. For example, T8 described, \textit{``Right now, it doesn't really feel like a pet. It feels more like a servant.''} Some even resisted with the idea of a robot as a social partner and preferred it to remain focused on tasks. As T2 put it, \textit{``Friends need to be human. That's how I'm feeling. I just think it'd be most useful to do things that I don't want to do. [...] A physical thing that would have that same level of emotional intelligence---I don't like that. That's creepy.''}

\section{Discussion}
Our study highlights that neurodivergent (ND) and neurotypical (NT) individuals engage with a domestic robot dog differently, even when completing the same task. ND participants prioritized teaching and building a connection with the robot, gaining self-efficacy and companionship from the interaction, while NT participants tended to emphasize efficiency and functionality. Yet, most existing research on domestic robots has centered on NT perspectives, advancing strategies to maximize functional use~\citep{hu2024general, lisondra2025embodied, shiokawa2025beyond}. This aligns with broader HCI critiques that technologies are often designed from an NT-centered standpoint, overlooking ND individuals’ interests and motivations~\citep{spiel2019agency}. In response, scholars have argued for approaches that foreground ND agency by starting from their interests, motivations, and sources of joy~\citep{spiel2019agency, spiel2021purpose}.

Our research contributes to this line of work by showing how augmenting a domestic robot dog with an LLM-powered chatbot interface enables ND participants to demonstrate teaching strategies consistent with established scaffolding frameworks~\citep{wood1976role, hogan1997scaffolding}. INT's overall design—explanations, feedback opportunities, and less efficient navigation behavior—may have created opportunities for ND participants to reflect on its behavior and adapt their feedback accordingly. More importantly, ND participants described a sense of \textit{being heard,} as they could see their feedback directly shaping the robot’s responses and behaviors. This experience could foster their self-efficacy, highlighting important design opportunities for domestic robots to support ND individuals in their everyday lives. 

We also found that ND participants more often attributed mind-like qualities---across both Experience and Agency dimensions---to the robot than NT participants. Prior research on ND individuals' theory of mind toward robots has primarily used non-verbal social cues---such as gaze, pointing, and gestures---to elicit mind attribution or train ToM-related skills in clinical or educational settings~\citep{duboissage2024people, ghiglino2025enhancing}. Our study contributes to this line of work by exploring how mind attribution could emerge through natural dialogue when ND adults engage with an LLM-powered domestic robot in everyday, real-time collaboration.

Taken together, our work extends Learning-by-Teaching (LbT) robot research for ND individuals, which has typically focused on narrow educational settings where users train robots on specific skills~\citep{gargot2021it, lemaignan2016learning,jimenez2017collaborative}. Going beyond this line of research, we show how LbT can be more broadly applied through LLM-powered interactions with domestic robots. Drawing on the teaching strategies observed in our findings (Section~\ref{sec:result_scaffolding}), we suggest three design implications for future domestic robots that aim to support ND users from an LbT perspective.

\subsection{Supporting Exploratory Engagement and Capability Testing} 
Our ND participants often began their interaction with the robot by probing its abilities---for instance, asking it to recognize unrelated objects or perform playful actions---before engaging with the main task. This exploratory behavior may serve an important role in how ND users establish rapport and agency, actively testing and shaping their relationship with the robot. While prior work has shown that early users of domestic service robots who engage in curiosity-driven probing tend to show higher engagement~\citep{law2017wizard}, our findings reveal that this pattern is especially pronounced among ND users compared to NT users.

Building on this finding, we recommend that researchers and designers develop domestic robots that could acknowledge and support this exploratory phase for potential ND users. For example, robots might automatically detect user intention for exploratory commands and provide transparent feedback about their current capabilities (e.g., \texttt{I cannot jump, but I can roll.}). Or, robots might transform failed commands into teachable moments by self-assessing failure reasons and asking potential suggestions. Research on explainable AI suggests that providing such clear feedback reduces expectation mismatches and enhances trust~\citep{amershi2019guidelines, liao2020questioning}. In our study, we observed that such explanations sometimes opened opportunities for ND participants to better understand the robot’s capabilities, supporting their teaching-oriented engagement. 

\subsection{Enabling Step-by-Step Guidance} \label{sec:step_by_step}
In our study, ND participants often broke their instructions into smaller, manageable steps and adapted their teaching strategies when the robot struggled with their initial complex commands. They responded to these errors with patience, unlike NT users in prior work who reacted with disappointment and showed reduced willingness to collaborate~\citep{kwon2016human}. ND participants’ tolerance for robot errors may stem from a teaching-oriented mindset. As observed in child-robot interaction studies~\citep{serholt2020trouble}, they often perceived the robot as a human-like tutee or a novice learner, treating breakdowns as opportunities to guide rather than reasons to disengage.

To better support ND users’ teaching-oriented interaction styles, future domestic robot interfaces could make the effects of step-by-step guidance clearly visible, as visibility can increase users’ awareness of their influence~\cite{kim2020enriched}. For example, D10 noted that the robot’s clear explanation of how it incorporated his sequential feedback gave him a sense of accomplishment and agency. Therefore, a \textit{progress bar} can visually reflect how the robot incorporates users’ step-by-step feedback.
Moreover, as many LLM engines rely on chain-of-thought prompting~\cite{wei2023chain} to improve reasoning accuracy, interfaces could surface these intermediate reasoning steps and allow users to intervene at specific stages. Such step-by-step interfaces may not only validate their teaching role~\citep{ramos2020interactive} but also strengthen their sense of competence and agency~\citep{sailer2017gamification, amabile2011progress}.

\subsection{Leveraging Environmental Cues} 
In our study, ND participants more frequently guided the robot using indirect contextual hints---such as referencing nearby objects or locations (e.g., \texttt{Turn to where the kitchen is}) instead of directly specifying the target's location (e.g., \texttt{The apple is behind you}). These commands reflect a situated instructional approach in which users expect the robot to infer meaning from the shared physical environment. While prior HRI research has noted that these spatial and contextual references can support human-robot collaboration ~\citep{goodrich2007human} and promote more fluent task execution~\citep{shridhar2017grounding, dogan2020impact}, our findings suggest that ND participants may rely on these strategies more frequently than NT participants.

To support this interaction strategy, domestic robots for ND users should be designed to interpret environmentally grounded cues within the shared space. Prior research suggests that robots capable of understanding spatial and semantic expressions (e.g., \textit{the thing next to the fridge}) can improve not only efficiency but also user experience and engagement~\citep{shridhar2017grounding, bonarini2020communication}. For ND users, supporting these strategies can make communication feel easier and better match their natural way of giving instructions. Interfaces could visualize the robot’s interpretation of such cues or prompt for clarification when needed. One concrete approach is to surface a list of objects or spatial landmarks the robot currently recognizes, helping users ground their instructions more easily. 
Robots could also proactively propose interpretations (e.g., \texttt{Do you mean the counter next to the sink?}) or allow users to correct wrong spatial assumptions through lightweight gestures or voice confirmations.
These features can enhance shared understanding of the environment and make giving instructions more intuitive for ND users, ultimately reinforcing their sense of collaborative partnership with the robots.

\subsection{Limitations and Future Work}
\subsubsection{Study Design and Ecological Validity} \label{sec:limit_study_design}

Our ND participants were recruited from a single postsecondary program for students with IDD, which bounds the scope of our findings to ND young adults with IDD rather than to ND individuals in general. Other ND groups, such as autistic adults or adults with ADHD, may differ in their interaction preferences and in how they approach teaching a robot.

Another limitation lies in our study scenario, which simplified real-world situations and required only two- to three-turn interactions in a mock home-like environment. While this setup enabled controlled data collection, it was limited to capturing the complexities of real-world, long-term human–robot interaction, potentially resulting in a less meaningful user interaction experience. However, we argue that we were able to observe clear behavioral differences, which show statistically significant effects as described in Section~\ref{sec:results}. In addition, our interview data suggests one more possibility: robot explainability and user intervention may become even more important in high-risk scenarios. For example, D1 said it would be helpful for the robot to explain its reasoning especially when "cleaning up the floor if it’s messy," while T2 noted its necessity when handling fragile objects. Therefore, future work should extend this research to long-term, realistic settings involving more advanced autonomous navigation and manipulation. 

A related methodological consideration concerns the comparability of conditions across participant groups. To reduce the cognitive and sensorimotor demands associated with direct typing for ND participants~\citep{barnett2024typing, lecunff2024neurodiversity}---consistent with need-based accommodation principles~\citep{ketterlin2006accommodations, weis2019assessing}---ND participants provided verbal responses transcribed by a researcher, while NT participants typed directly. Although this accommodation was intentionally designed to support accessibility, it introduces a tradeoff between accessibility and experimental comparability. To account for this difference in our analyses, our finding in Section~\ref{sec:result_teaching}---the number of feedback words---was reported because prior research~\citep{litman2004spoken} has found that word count does not significantly differ between spoken and typed input in task-oriented human–computer dialogue. However, future studies should provide identical response modalities across ND and NT groups to strengthen internal validity. Additionally, participants' prior familiarity with chatbots was not directly assessed, which could influence their comfort level and communication style. While the standardized tutorial may have reduced variability related to chat interface familiarity, prior chatbot experience remains a potential confounding factor that future work should explicitly measure.

A further limitation concerns which aspects of INT's design elicited ND participants' teaching-oriented engagement. As summarized in Table 1, INT and WOZ are contrasting bundled system designs differing along multiple dimensions, and our study cannot separate their contributions. It would also be valuable to investigate how different system design choices shape users’ interaction patterns and overall experience. For instance, we chose a text-based chatbot interface over voice interaction to minimize recognition errors and latency while providing unified visual and text updates. This modality is also more practical for typical navigation tasks in the home, where the robot often moves into another room and is not co-present with the user. However, exploring alternative modalities, such as voice, haptic, or multimodal interfaces, could yield richer insights into how modality shapes engagement. In addition, we chose a quadrupedal robot because its mobility is useful for navigating unstructured home environments—such as stairs and thresholds. In our study, its resemblance to household pets may have contributed to ND participants expressing affection toward the robot. However, since our focus was to compare how ND and NT users engage with the same robot, it is still meaningful to observe different interaction patterns within a fixed embodiment. Future work should further explore how robot appearance shapes these differences by comparing a broader range of embodiments. Finally, we implemented our system using GPT-4o, which demonstrated competitive performance in embodied reasoning and multimodal interaction at the time of the study~\cite{yang2025embodiedbench}. Future studies could compare the reasoning capabilities of different LLMs or scripted baselines to better understand their effects on users' teaching behaviors and collaboration dynamics. 

\subsubsection{Longitudinal Interaction, Temporal Modeling, and Mind Perception Analysis}

Sustaining ND users’ teaching engagement across repeated interactions remains an important open question that our single-session design could not address. As users repeatedly collaborate with a robot on similar tasks, they may expect the robot to learn from prior interactions, requiring progressively less detailed instruction over time. Without such cross-session learning and memory, users may experience frustration or disengagement as the novelty of the interaction wears off~\citep{leite2013social}. At the same time, such robot learning introduces an important design challenge. As robots become more capable, opportunities for user guidance and interaction may naturally decrease, potentially reducing engagement over time. Future systems may therefore benefit from personalization mechanisms that recall prior guidance, adapt to user preferences, and preserve opportunities for meaningful user involvement even as the robot improves~\citep{clabaugh2019long}. For example, the progress visualization proposed in Section~\ref{sec:step_by_step} could be extended across sessions to surface the robot’s accumulated memory of prior user guidance, giving users a tangible sense of how their teaching has shaped the robot’s behavior over time.

Beyond this cross-session view, another limitation concerns the temporal pattern of dialogic interaction within a single session. Although we analyzed how feedback timing, response contingency, and LLM latency in Section~\ref{sec:result_teaching} might have contributed to users’ perception of the robot’s agency, these analyses fall short of systematic temporal modeling. In particular, it remains unclear whether the interaction reflected genuine collaboration or a turn-taking illusion driven by latency. We leave this question for future work employing systematic temporal modeling.

We also note a limitation in our interpretation of ND participants' teaching orientation, mind attribution, self-efficacy, and companionship (Section~\ref{sec:result_tom} and ~\ref{sec:result_benefit}). Our analysis relied on interpretive coding rather than standardized measures of these constructs, and was situated in a task-oriented collaboration with a domestic assistive robot; different patterns may emerge in other contexts, such as interactions with social robots designed for emotional companionship. Future work should examine them more systematically using validated measures, such as the Mind Perception Survey~\citep{gray2007dimensions} and the Self-Efficacy in Human-Robot Interaction Scale~\citep{rosenthal2018development}, across diverse interaction scenarios.

\section{Conclusion}
Our study revealed a clear divergence in how neurodivergent (ND) and neurotypical (NT) participants engaged with a LLM–powered domestic robot. ND participants perceived the robot as a teachable partner---actively offering feedback, experimenting with strategies, and cultivating emotional bonds---whereas NT participants treated it as a functional tool, emphasizing efficiency and minimal effort. This reframing positions ND users not as passive recipients but as active teachers, thereby extending the learning-by-teaching paradigm into everyday human-robot collaboration and challenging the efficiency-centered assumptions that dominate current robot design.

Building on this perspective, we identify three design directions for more inclusive domestic robots: (1) supporting playful capability exploration, (2) enabling step-by-step guidance that highlights incremental progress, and (3) responding effectively to environmental cues. Together, these features can foster self-efficacy, reflection, and companionship, creating richer human–robot relationships. As domestic robots are becoming an integral part of our lives, designing for user agency and engagement is essential---especially for ND individuals---not only for usability, but also for ensuring that these technologies advance inclusive human-centered collaboration in the home.

\begin{acks}
This work was supported by the National Science Foundation under Grant No. 2444572, the Industrial Technology Innovation Program (P0028404) of the Ministry of Industry, Trade and Energy of Korea, and the internal fund/grant of Electronics and Telecommunications Research Institute (ETRI) [25YD1100]. SJ was supported by the Kwanjeong Foundation (2022). Any opinions, findings, and conclusions or recommendations expressed in this material are those of the author(s) and do not necessarily reflect the views of any sponsor.
\end{acks}

\bibliographystyle{ACM-Reference-Format}
\bibliography{reference}

@book{efron1993introduction,
  title     = {An Introduction to the Bootstrap},
  author    = {Efron, Bradley and Tibshirani, Robert J.},
  series    = {Monographs on Statistics and Applied Probability},
  volume    = {57},
  year      = {1993},
  publisher = {Chapman \& Hall},
  address   = {New York, NY}
}

@article{lowy2023building,
  title={Building causal agency in autistic students through iterative reflection in collaborative transition planning},
  author={Lowy, Rachel and Lee, Chung Eun and Abowd, Gregory D and Kim, Jennifer G},
  journal={Proceedings of the ACM on Human-Computer Interaction},
  volume={7},
  number={CSCW2},
  pages={1--26},
  year={2023},
  publisher={ACM, New York, NY, USA}
}

@inproceedings{kim2020enriched,
  title={Enriched social translucence in medical crowdfunding},
  author={Kim, Jennifer G and Kong, Ha-Kyung and Hong, Hwajung and Karahalios, Karrie},
  booktitle={Proceedings of the 2020 ACM Designing Interactive Systems Conference},
  pages={1465--1477},
  year={2020}
}

@inproceedings{hong2012socialmirror,
  title={SocialMirror: motivating young adults with autism to practice life skills in a social world},
  author={Hong, Hwajung and Kim, Jennifer G and Abowd, Gregory D and Arriaga, Rosa I},
  booktitle={Proceedings of the ACM 2012 conference on Computer Supported Cooperative Work Companion},
  pages={41--42},
  year={2012}
}

@article{rosenthal2018development,
  title={Development and Validation of the Self-Efficacy in Human-Robot-Interaction Scale ({SE-HRI})},
  author={{Rosenthal-von der P{\"u}tten}, Astrid M. and Bock, Nikolai},
  journal={ACM Transactions on Human-Robot Interaction},
  volume={7},
  number={3},
  articleno={21},
  year={2018},
  publisher={ACM}
}

@book{rosenthal1991meta,
  title     = {Meta-Analytic Procedures for Social Research},
  author    = {Rosenthal, Robert},
  edition   = {Revised},
  series    = {Applied Social Research Methods Series},
  volume    = {6},
  year      = {1991},
  publisher = {SAGE Publications},
  address   = {Newbury Park, CA}
}

@article{anderson2018evaluation,
  title={On evaluation of embodied navigation agents},
  author={Anderson, Peter and Chang, Angel and Chaplot, Devendra Singh and Dosovitskiy, Alexey and Gupta, Saurabh and Koltun, Vladlen and Kosecka, Jana and Malik, Jitendra and Mottaghi, Roozbeh and Savva, Manolis and Zamir, Amir R.},
  journal={arXiv preprint arXiv:1807.06757},
  year={2018}
}

@inproceedings{yokoyama2024vlfm,
  title={Vlfm: Vision-language frontier maps for zero-shot semantic navigation},
  author={Yokoyama, Naoki and Ha, Sehoon and Batra, Dhruv and Wang, Jiuguang and Bucher, Bernadette},
  booktitle={2024 IEEE International Conference on Robotics and Automation (ICRA)},
  pages={42--48},
  year={2024},
  organization={IEEE}
}

@article{dubois2024people, 
  title   = {People with Autism Spectrum Disorder Could Interact More Easily with a Robot than with a Human: Reasons and Limits},
  author  = {Dubois-Sage, M. and Jacquet, B. and Jamet, F. and Baratgin, J.},
  journal = {Behavioral Sciences},
  volume  = {14},
  number  = {2},
  pages   = {131},
  year    = {2024},
  publisher = {MDPI},
}

@article{kim2013social,
  title   = {Social robots as embedded reinforcers of social behavior in children with autism},
  author  = {Kim, E. S. and Berkovits, L. D. and Bernier, E. P. and Leyzberg, D. and Shic, F. and Paul, R. and Scassellati, B.},
  journal = {Journal of Autism and Developmental Disorders},
  volume  = {43},
  number  = {5},
  pages   = {1038--1049},
  year    = {2013},
  publisher = {Springer}
}

@article{raptopoulou2021human, 
  title   = {Human-robot interaction for social skill development in children with ASD: A literature review},
  author  = {Raptopoulou, A. and Komnidis, A. and Bamidis, P. D. and Astaras, A.},
  journal = {Healthcare Technology Letters},
  volume  = {8},
  number  = {4},
  pages   = {90--96},
  year    = {2021},
  publisher = {IET}
}

@article{clabaugh2019long,
  title   = {Long-Term Personalization of an In-Home Socially Assistive Robot for Children With Autism Spectrum Disorders},
  author  = {Clabaugh, C. and Mahajan, K. and Jain, S. and Pakkar, R. and Becerra, D. and Shi, Z. and Deng, E. and Lee, R. and Ragusa, G. and Matarić, M.},
  journal = {Frontiers in Robotics and AI},
  volume  = {6},
  pages   = {110},
  year    = {2019},
  publisher = {Frontiers}
}

@article{leite2013social,
  title     = {Social Robots for Long-Term Interaction: A Survey},
  author    = {Leite, I. and Martinho, C. and Paiva, A.},
  journal   = {International Journal of Social Robotics},
  volume    = {5},
  number    = {2},
  pages     = {291--308},
  year      = {2013},
  publisher = {Springer},
}

@article{campagna2025trust,
  title     = {A Systematic Review of Trust Assessments in Human--Robot Interaction},
  author    = {Campagna, Giulio and Rehm, Matthias},
  journal   = {ACM Transactions on Human-Robot Interaction},
  volume    = {14},
  number    = {2},
  year      = {2025},
  publisher = {ACM}
}

@article{cohav2025looks,
  title={Do Looks Matter? Exploring Functional and Aesthetic Design Preferences for a Robotic Guide Dog},
  author={Cohav, Aviv L and Gong, A Xinran and Kim, J Taery and Zeagler, Clint and Ha, Sehoon and Walker, Bruce N},
  journal={International Conference on Robot and Human Interactive Communication (RO-MAN)},
  year={2025}
}

@article{shapiro1965anova,
  title={An analysis of variance test for normality (complete samples)},
  author={Shapiro, S. S. and Wilk, M. B.},
  journal={Biometrika},
  volume={52},
  number={3--4},
  pages={591--611},
  year={1965}
}

@incollection{schaefer2016trustscale,
  author    = {Schaefer, Kristin E.},
  title     = {Measuring Trust in Human-Robot Interactions: Development of the “Trust Perception Scale-HRI”},
  booktitle = {Robust Intelligence and Trust in Autonomous Systems},
  pages     = {191--218},
  publisher = {Springer},
  year      = {2016}
}

@book{norman1988psychology,
  title     = {The Psychology of Everyday Things},
  author    = {Norman, Donald A.},
  year      = {1988},
  publisher = {Basic Books},
  address   = {New York, NY}
}

@article{ryan2000self,
  title   = {Self-Determination Theory and the Facilitation of Intrinsic Motivation, Social Development, and Well-Being},
  author  = {Ryan, Richard M. and Deci, Edward L.},
  journal = {American Psychologist},
  volume  = {55},
  number  = {1},
  pages   = {68--78},
  year    = {2000}
}

@article{kapp2013deficit,
  title={Deficit, difference, or both? Autism and neurodiversity},
  author={Kapp, Steven K. and Gillespie-Lynch, Kristen and Sherman, Lauren E. and Hutman, Ted},
  journal={Developmental Psychology},
  volume={49},
  number={1},
  pages={59--71},
  year={2013},
  publisher={American Psychological Association},
}

@article{scassellati2012robots,
  title={Robots for use in autism research},
  author={Scassellati, Brian and Admoni, Henny and Matarić, Maja},
  journal={Annual Review of Biomedical Engineering},
  volume={14},
  pages={275--294},
  year={2012},
  publisher={Annual Reviews},
}

@article{kim2025adoption,
  title={Adoption of home service robots: Exploring household differences in perceived usefulness},
  author={Kim, Minjun},
  journal={IEEE Access},
  volume={13},
  pages={64737--64749},
  year={2025},
  publisher={IEEE}
}

@article{fortunati2018robotization,
  title={Robotization and the domestic sphere},
  author={Fortunati, Leopoldina},
  journal={New Media \& Society},
  volume={20},
  number={8},
  pages={2673--2690},
  year={2018},
  month=aug,
  publisher={SAGE}
}

@inproceedings{cui2023no,
  title={No, to the right: Online language corrections for robotic manipulation via shared autonomy},
  author={Cui, Yuchen and Karamcheti, Siddharth and Palleti, Raj and Shivakumar, Nidhya and Liang, Percy and Sadigh, Dorsa},
  booktitle={Proceedings of the 2023 ACM/IEEE International Conference on Human-Robot Interaction},
  pages={93--101},
  year={2023},
  month=mar,
  publisher={ACM}
}

@inproceedings{yang2025embodiedbench,
  title={{EmbodiedBench}: Comprehensive benchmarking multi-modal large language models for vision-driven embodied agents},
  author={Yang, Rui and Chen, Hanyang and Zhang, Junyu and Zhao, Mark and Qian, Cheng and Wang, Kangrui and Wang, Qineng and Koripella, Teja Venkat and Movahedi, Marziyeh and Li, Manling and Ji, Heng and Zhang, Huan and Zhang, Tong},
  booktitle={Proceedings of the 42nd International Conference on Machine Learning},
  series={Proceedings of Machine Learning Research},
  volume={267},
  pages={70576--70631},
  publisher={PMLR},
  year={2025}
}

@inproceedings{brown2020language,
  title={Language models are few-shot learners},
  author={Brown, Tom and Mann, Benjamin and Ryder, Nick and Subbiah, Melanie and Kaplan, Jared D. and Dhariwal, Prafulla and Neelakantan, Arvind and Shyam, Pranav and Sastry, Girish and Askell, Amanda and Agarwal, Sandhini and Herbert-Voss, Ariel and Krueger, Gretchen and Henighan, Tom and Child, Rewon and Ramesh, Aditya and Ziegler, Daniel and Wu, Jeffrey and Winter, Clemens and Hesse, Chris and Chen, Mark and Sigler, Eric and Litwin, Mateusz and Gray, Scott and Chess, Benjamin and Clark, Jack and Berner, Christopher and McCandlish, Sam and Radford, Alec and Sutskever, Ilya and Amodei, Dario},
  booktitle={Advances in Neural Information Processing Systems},
  volume={33},
  pages={1877--1901},
  year={2020}
}

@inproceedings{zachiotis2018survey,
  title={A survey on the application trends of home service robotics},
  author={Zachiotis, Georgios A. and Andrikopoulos, George and Gornez, Randy and Nakamura, Keisuke and Nikolakopoulos, George},
  booktitle={2018 IEEE International Conference on Robotics and Biomimetics (ROBIO)},
  pages={},
  year={2018},
  publisher={IEEE}
}

@article{young2009toward,
  title={Toward acceptable domestic robots: Applying insights from social psychology},
  author={Young, James E. and Hawkins, Richard and Sharlin, Ehud and Igarashi, Takeo},
  journal={International Journal of Social Robotics},
  volume={1},
  number={1},
  pages={95--108},
  year={2009},
  publisher={Springer}
}

@article{frazier2025relationship,
  title={The relationship between perceived agency and trust in robots},
  author={Frazier, Chelsea R. and McCurry, J. Malcolm and Zish, Kevin and Trafton, J. Gregory},
  journal={International Journal of Social Robotics},
  volume={17},
  number={8},
  pages={1563--1578},
  year={2025},
  publisher={Springer}
}

@article{gao2025consumer,
  title={Consumer acceptance of social robots in domestic settings: A human-robot interaction perspective},
  author={Gao, Yajie and Chang, Yaping and Yang, Tangwutu and Yu, Zhihao},
  journal={Journal of Retailing and Consumer Services},
  volume={82},
  pages={104075},
  year={2025},
  issn={0969-6989},
  publisher={Elsevier}
}

@inproceedings{axelsson2019participatory,
  author={Axelsson, Minja and Racca, Mattia and Weir, Daryl and Kyrki, Ville},
  title={A participatory design process of a robotic tutor of assistive sign language for children with autism},
  booktitle={2019 28th IEEE International Conference on Robot and Human Interactive Communication (RO-MAN)},
  pages={1--8},
  year={2019},
  publisher={IEEE},
}

@inproceedings{shiokawa2025beyond,
  title={Beyond vacuuming: How can we exploit domestic robots' idle time?},
  author={Shiokawa, Yoshiaki and Chen, Winnie and Nittala, Aditya Shekhar and Alexander, Jason and Sharma, Adwait},
  booktitle={Proceedings of the 2025 CHI Conference on Human Factors in Computing Systems},
  pages={733},
  numpages={17},
  year={2025},
  publisher={Association for Computing Machinery},
  address={New York, NY, USA}
}

@article{soni2024advancing,
  title={Advancing household robotics: Deep interactive reinforcement learning for efficient training and enhanced performance},
  author={Soni, Arpita},
  journal={Journal of Electrical Systems},
  volume={20},
  number={3s},
  pages={1349--1355},
  year={2024},
  month=apr,
  issn={1112-5209},
  publisher={Science Research Society}
}

@article{cabibihan2013why,
  title={Why robots? A survey on the roles and benefits of social robots in the therapy of children with autism},
  author={Cabibihan, John-John and Javed, Hifza and Ang, Marcelo and Aljunied, Sharifah Mariam},
  journal={International Journal of Social Robotics},
  volume={5},
  number={4},
  pages={593--618},
  year={2013},
  publisher={Springer},
}

@inproceedings{forlizzi2007robotic,
  title={How robotic products become social products: An ethnographic study of cleaning in the home},
  author={Forlizzi, Jodi},
  booktitle={Proceedings of the ACM/IEEE International Conference on Human-Robot Interaction},
  year={2007},
  publisher={Association for Computing Machinery},
  address={New York, NY, USA}
}

@inproceedings{forlizzi2006service,
  title={Service robots in the domestic environment: A study of the roomba vacuum in the home},
  author={Forlizzi, Jodi and DiSalvo, Carl},
  booktitle={Proceedings of the 1st ACM SIGCHI/SIGART Conference on Human-Robot Interaction},
  year={2006},
  publisher={Association for Computing Machinery},
  address={New York, NY, USA}
}

@inproceedings{zhang2025balancing,
  title={Balancing user control and perceived robot social agency through the design of end-user robot programming interfaces},
  author={Zhang, A. W. and Queiroz, R. and Sebo, S.},
  booktitle={Proceedings of the 20th ACM/IEEE International Conference on Human-Robot Interaction},
  pages={899--908},
  year={2025},
  address={Melbourne, Australia},
  publisher={IEEE}
}

@article{prescott2021are,
  title={Are friends electric? The benefits and risks of human-robot relationships},
  author={Prescott, Tony J. and Robillard, Julie M.},
  journal={iScience},
  volume={24},
  number={1},
  pages={101993},
  year={2021},
  publisher={Elsevier}
}

@article{mavridis2015review,
  title={A review of verbal and non-verbal human--robot interactive communication},
  author={Mavridis, Nikolaos},
  journal={Robotics and Autonomous Systems},
  volume={63},
  pages={22--35},
  year={2015},
  issn={0921-8890},
  publisher={Elsevier}
}

@article{jackson2021theory,
  title={A theory of social agency for human--robot interaction},
  author={Jackson, R. B. and Williams, T.},
  journal={Frontiers in Robotics and AI},
  volume={8},
  pages={687726},
  year={2021},
  publisher={Frontiers}
}

@article{floridi2004morality,
  title={On the morality of artificial agents},
  author={Floridi, Luciano and Sanders, J. W.},
  journal={Minds and Machines},
  volume={14},
  pages={349--379},
  year={2004},
  publisher={Springer}
}

@article{floridi2008method,
  title={The method of levels of abstraction},
  author={Floridi, Luciano},
  journal={Minds and Machines},
  volume={18},
  pages={303--329},
  year={2008},
  publisher={Springer}
}

@inproceedings{maignan2024emotion,
  title={Emotion-behavior interplay in human animal-robot interaction (HARI)},
  author={Maignan, Arielle and Xie, Derek and Ha, Sehoon and Kim, Jennifer and Park, Chung Hyuk},
  booktitle={Companion of the 2024 ACM/IEEE International Conference on Human-Robot Interaction},
  pages={727--731},
  year={2024},
  publisher={Association for Computing Machinery},
  address={New York, NY, USA},
}

@MISC{unitree ,
author =   {},
title =    {{Unitree Robotics}},
year = {},
url = {https://www.unitree.com/}
}

@misc{openai,
  title        = {{OpenAI API}},
  url          = {https://platform.openai.com/docs/models}
}

@inproceedings{liu2023grounding,
  title={Grounding DINO: Marrying DINO with grounded pre-training for open-set object detection},
  author={Liu, Shouqiang and Li, Peng and Zhang, Wenxuan and Wang, Qi and Li, Shijie and Zhang, Xinlong and Chen, Hanjun},
  booktitle={Proceedings of the IEEE/CVF Conference on Computer Vision and Pattern Recognition (CVPR)},
  pages={11175--11186},
  year={2023},
  publisher={IEEE}
}

@inproceedings{kirillov2023segment,
  title={Segment anything},
  author={Kirillov, Alexander and Mintun, Eric and Ravi, Nikhila and Mao, Hanzi and Rolland, Chloe and Gustafson, Laura and Xiao, Tete and Whitehead, Spencer and Berg, Alexander C. and Lo, Wan-Yen and Doll{\'a}r, Piotr and Girshick, Ross},
  booktitle={Proceedings of the IEEE/CVF International Conference on Computer Vision (ICCV)},
  pages={4015--4026},
  year={2023}
}

@article{bhat2023zoedepth,
  title={ZoeDepth: Zero-shot transfer by combining relative and metric depth},
  author={Bhat, Shariq Farooq and Birkl, Reiner and Wofk, Diana and Wonka, Peter and M{\"u}ller, Matthias},
  journal={arXiv preprint arXiv:2302.12288},
  year={2023},
}

@inproceedings{gonzalezarenas2023promptbook,
  title={How to prompt your robot: A promptbook for manipulation skills with code as policies},
  author={Gonzalez Arenas, Montserrat and Xiao, Ted and Singh, Sumeet and Jain, Vidhi and Ren, Allen Z. and Vuong, Quan and Varley, Jake and Herzog, Alexander and Leal, Isabel and Kirmani, Sean and Prats, Mario and Sadigh, Dorsa and Sindhwani, Vikas and Rao, Kanishka and Liang, Jacky and Zeng, Andy},
  booktitle={2024 IEEE International Conference on Robotics and Automation (ICRA)},
  pages={4340--4348},
  year={2024},
  publisher={IEEE}
}

@inproceedings{singh2023progprompt,
  title={Progprompt: Generating situated robot task plans using large language models},
  author={Singh, Ishika and Blukis, Valts and Mousavian, Arsalan and Goyal, Ankit and Xu, Danfei and Tremblay, Jonathan and Fox, Dieter and Thomason, Jesse and Garg, Animesh},
  booktitle={Proceedings of the 2023 IEEE International Conference on Robotics and Automation (ICRA)},
  pages={11523--11530},
  year={2023},
  publisher={IEEE}
}

@article{vemprala2023chatgpt,
  title={ChatGPT for robotics: Design principles and model abilities},
  author={Vemprala, Sai H. and Bonatti, Rogerio and Bucker, Arthur and Kapoor, Ashish},
  journal={IEEE Access},
  volume={12},
  pages={55682--55696},
  year={2024},
  publisher={IEEE}
}

@article{vemprala2023grid,
  title={GRID: A platform for general robot intelligence development},
  author={Vemprala, Sai and Chen, Shuhang and Shukla, Abhinav and Narayanan, Dinesh and Kapoor, Ashish},
  journal={arXiv preprint arXiv:2310.00887},
  year={2023},
}

@inproceedings{majumdar2022zson,
  title={ZSON: Zero-shot object-goal navigation using multimodal goal embeddings},
  author={Majumdar, Arjun and Aggarwal, Gunjan and Devnani, Bhavika and Hoffman, Judy and Batra, Dhruv},
  booktitle={Advances in Neural Information Processing Systems},
  volume={35},
  pages={32340--32352},
  year={2022},
  publisher={Curran Associates, Inc.}
}

@inproceedings{zhou2023esc,
  title={ESC: Exploration with soft commonsense constraints for zero-shot object navigation},
  author={Zhou, Kaiwen and Zheng, Kaizhi and Pryor, Connor and Shen, Yilin and Jin, Hongxia and Getoor, Lise and Wang, Xin Eric},
  booktitle={Proceedings of the 40th International Conference on Machine Learning},
  series={Proceedings of Machine Learning Research},
  volume={202},
  pages={42829--42842},
  publisher={PMLR},
  year={2023}
}

@article{kim2023transforming,
  title={Transforming a quadruped into a guide robot for the visually impaired: Formalizing wayfinding, interaction modeling, and safety mechanism},
  author={Kim, J Taery and Yu, Wenhao and Kothari, Yash and Tan, Jie and Turk, Greg and Ha, Sehoon},
  journal={Conference on Robot Learning},
  year={2023}
}

@article{braun2006thematic,
  title={Using thematic analysis in psychology},
  author={Braun, Virginia and Clarke, Victoria},
  journal={Qualitative Research in Psychology},
  volume={3},
  number={2},
  pages={77--101},
  year={2006},
  publisher={Taylor \& Francis}
}

@misc{otterai,
  author       = {},
  title        = {{Otter.ai}},
  url          = {https://otter.ai/home}
}

@article{miller2022whats,
  title={What’s in the Black Box? The False Negative Mechanisms Inside Object Detectors},
  author={Miller, Dimity and Moghadam, Peyman and Cox, Mark and Wildie, Matt and Jurdak, Raja},
  journal={IEEE Robotics and Automation Letters},
  volume={7},
  number={3},
  pages={8510--8517},
  year={2022},
  publisher={IEEE}
}

@article{wood1976role,
  title={The role of tutoring in problem solving},
  author={Wood, David and Bruner, Jerome S. and Ross, Gail},
  journal={Journal of Child Psychology and Psychiatry},
  volume={17},
  number={2},
  pages={89--100},
  year={1976},
  publisher={Wiley Online Library},
}

@book{hogan1997scaffolding,
  title={Scaffolding student learning: Instructional approaches and issues},
  author={Hogan, Kathleen and Pressley, Michael},
  year={1997},
  publisher={Brookline Books}
}

@inproceedings{law2017wizard,
  title={A Wizard-of-Oz Study of Curiosity in Human-Robot Interaction},
  author={Law, Edith and Cai, Vicky and Liu, Qi Feng and Sasy, Sajin and Goh, Joslin and Blidaru, Alex and Kuli{\'c}, Dana},
  booktitle={2017 26th IEEE International Symposium on Robot and Human Interactive Communication (RO-MAN)},
  pages={607--614},
  year={2017},
  publisher={IEEE}
}

@inproceedings{kwon2016human,
  title={Human expectations of social robots},
  author={Kwon, Minae and Jung, Malte F. and Knepper, Ross A.},
  booktitle={Proceedings of the 2016 ACM/IEEE International Conference on Human-Robot Interaction (HRI)},
  pages={463--464},
  year={2016},
  publisher={IEEE}
}

@article{serholt2020trouble,
  title={Trouble and Repair in Child--Robot Interaction: A Study of Complex Interactions With a Robot Tutee in a Primary School Classroom},
  author={Serholt, Sofia and Pareto, Lena and Ekstr{\"o}m, Sara and Ljungblad, Sara},
  journal={Frontiers in Robotics and AI},
  volume={7},
  year={2020},
  issn={2296-9144},
  publisher={Frontiers Media SA}
}

@inproceedings{shridhar2017grounding,
  title={Grounding Spatio-Semantic Referring Expressions for Human-Robot Interaction},
  author={Shridhar, Mohit and Hsu, David},
  booktitle={Proceedings of the IEEE/RSJ International Conference on Intelligent Robots and Systems (IROS)},
  year={2017},
  pages={4037--4044},
  publisher={IEEE}
}

@article{dogan2020impact,
  title={The impact of adding perspective-taking to spatial referencing during human--robot interaction},
  author={Doğan, Fethiye Irmak and Gillet, Sarah and Carter, Elizabeth J. and Leite, Iolanda},
  journal={Robotics and Autonomous Systems},
  volume={134},
  pages={103654},
  year={2020},
  publisher={Elsevier}
}

@article{bonarini2020communication,
  title={Communication in Human--Robot Interaction},
  author={Bonarini, Andrea},
  journal={Current Robotics Reports},
  volume={1},
  number={4},
  pages={279--285},
  year={2020},
  publisher={Springer},
}

@article{kulikovskiy2021can,
  title={Can Therapists Design Robot-Mediated Interventions and Teleoperate Robots Using VR to Deliver Interventions for ASD?},
  author={Kulikovskiy, Roman and Sochanski, Megan and Hijaz, Ala’aldin and Eaton, Matteson and Korneder, Jessica and Louie, Wing-Yue Geoffrey},
  journal={Proceedings of the IEEE International Conference on Robotics and Automation (ICRA)},
  volume={},
  number={},
  pages={3669--3676},
  year={2021},
  publisher={IEEE},
}

@article{scassellati2018improving,
  title={Improving social skills in children with ASD using a long-term, in-home social robot},
  author={Scassellati, Brian and Boccanfuso, Laura and Huang, Chien-Ming and Mademtzi, Marilena and Qin, Meiying and Salomons, Nicole and Ventola, Pamela and Shic, Frederick},
  journal={Science Robotics},
  volume={3},
  number={21},
  pages={eaat7544},
  year={2018},
  publisher={American Association for the Advancement of Science}
}

@article{ghiglino2025enhancing,
  title={Enhancing theory of mind in autism through humanoid robot interaction in a randomized controlled trial},
  author={Ghiglino, Davide and Floris, Federica and De Tommaso, Davide and Russi, Nicola Severino and Frulli, Alessia and Moretti, Silvia and Wykowska, Agnieszka},
  journal={Scientific Reports},
  volume={15},
  pages={27650},
  year={2025},
  publisher={Nature Publishing Group}
}

@article{valentine2020systematic,
  title={A systematic review evaluating the implementation of technologies to assess, monitor and treat neurodevelopmental disorders: A map of the current evidence},
  author={Valentine, Althea Z. and Brown, Beverley J. and Groom, Madeleine J. and Young, Emma and Hollis, Chris and Hall, Charlotte L.},
  journal={Clinical Psychology Review},
  volume={80},
  pages={101870},
  year={2020},
  publisher={Elsevier}
}

@article{so2018using,
  title={Using a social robot to teach gestural recognition and production in children with autism spectrum disorders},
  author={So, Wing-Chee and Wong, Miranda Kit-Yi and Lam, Carrie Ka-Yee and Lam, Wan-Yi and Chui, Anthony Tsz-Fung and Lee, Tsz-Lok and Ng, Hoi-Man and Chan, Chun-Hung and Fok, Daniel Chun-Wing},
  journal={Disability and Rehabilitation: Assistive Technology},
  volume={13},
  number={6},
  pages={527--539},
  year={2018},
  publisher={Taylor \& Francis}
}

@article{taheri2019teaching,
  title={Teaching music to children with autism: A social robotics challenge},
  author={Taheri, A. and Meghdari, A. and Alemi, M. and Pouretemad, H. R.},
  journal={Scientia Iranica},
  volume={26},
  pages={40--58},
  year={2019},
  publisher={Elsevier}
}

@article{marino2020outcomes,
  title={Outcomes of a robot-assisted social-emotional understanding intervention for young children with autism spectrum disorders},
  author={Marino, Flavia and Chil{\`a}, Paola and Trusso Sfrazzetto, Stefania and Carrozza, Cristina and Crimi, Ilaria and Failla, Chiara and Bus{\`a}, Mario and Bernava, Giuseppe and Tartarisco, Gennaro and Vagni, David and Ruta, Liliana and Pioggia, Giovanni},
  journal={Journal of Autism and Developmental Disorders},
  volume={50},
  number={6},
  pages={1973--1987},
  year={2020},
  publisher={Springer}
}

@inproceedings{ricks2010trends,
  title={Trends and considerations in robot-assisted autism therapy},
  author={Ricks, Daniel J. and Colton, Mark B.},
  booktitle={Proceedings of the 2010 IEEE International Conference on Robotics and Automation},
  pages={4354--4359},
  year={2010},
  publisher={IEEE}
}

@article{saleh2020robot,
  title={Robot applications for autism: A comprehensive review},
  author={Saleh, Mohammed A. and Hanapiah, Fazah Akhtar and Hashim, Habibah},
  journal={Disability and Rehabilitation: Assistive Technology},
  volume={16},
  number={6},
  pages={580--602},
  year={2020},
  publisher={Taylor \& Francis}
}

@article{huijnen2016mapping,
  title={Mapping robots to therapy and educational objectives for children with autism spectrum},
  author={Huijnen, Charlotte A.G.J. and Lexis, Monique A.S. and Jansens, Rianne and de Witte, Luc P.},
  journal={Journal of Autism and Developmental Disorders},
  volume={46},
  number={6},
  pages={2100--2114},
  year={2016},
  publisher={Springer}
}

@article{valencia2019impact,
  title={The impact of technology on people with autism spectrum disorder: A systematic literature review},
  author={Valencia, K. and Rusu, C. and Quiñones, D. and Jamet, E.},
  journal={Sensors},
  volume={19},
  number={20},
  pages={4485},
  year={2019},
  publisher={MDPI}
}

@article{so2019who,
  title={Who is a better teacher for children with autism? Comparison of learning outcomes between robot-based and human-based interventions in gestural production and recognition},
  author={So, Wing-Chee and Wong, Miranda Kit-Yi and Lam, Wan-Yi and Cheng, Chun-Ho and Ku, Sin-Ying and Lam, Ka-Yee and Huang, Ying and Wong, Wai-Leung},
  journal={Research in Developmental Disabilities},
  volume={86},
  pages={62--75},
  year={2019},
  publisher={Elsevier}
}

@article{li2025towards,
  title={Towards Emotion Co-regulation with LLM-powered Socially Assistive Robots: Integrating LLM Prompts and Robotic Behaviors to Support Parent-Neurodivergent Child Dyads},
  author={Li, Jing and Schijve, Felix and Li, Sheng and Yang, Yuye and Hu, Jun and Barakova, Emilia},
  journal={arXiv preprint arXiv:2507.10427},
  year={2025},
}

@article{spiel2019agency,
  title={Agency of autistic children in technology research—A critical literature review},
  author={Spiel, Katta and Frauenberger, Christopher and Keyes, Os and Fitzpatrick, Geraldine},
  journal={ACM Transactions on Computer-Human Interaction},
  volume={26},
  number={6},
  pages={38},
  year={2019},
  publisher={Association for Computing Machinery}
}

@article{spiel2021purpose,
  title={The purpose of play: How HCI games research fails neurodivergent populations},
  author={Spiel, Katta and Gerling, Kathrin},
  journal={ACM Transactions on Computer-Human Interaction},
  volume={28},
  number={2},
  pages={11},
  year={2021},
  publisher={Association for Computing Machinery}
}

@inproceedings{kong2024codesigning,
  title={Co-designing robot dogs with and for neurodivergent individuals: Opportunities and challenges},
  author={Kong, Ha-Kyung and Xie, Derek and Chandra, Ankith and Lowy, Rachel and Maignan, Arielle F. and Ha, Sehoon and Park, Chung Hyuk and Kim, Jennifer G.},
  booktitle={Proceedings of the 26th International ACM SIGACCESS Conference on Computers and Accessibility},
  pages={11},
  numpages={15},
  year={2024},
  publisher={Association for Computing Machinery},
  address={New York, NY, USA}
}

@article{rizvi2024are,
  title={Are Robots Ready to Deliver Autism Inclusion?: A Critical Review},
  author={Rizvi, Naba and Wu, William and Bolds, Mya and Mondal, Raunak and Begel, Andrew and Munyaka, Imani N. S.},
  journal={Proceedings of the 2024 CHI Conference on Human Factors in Computing Systems},
  volume={},
  number={},
  pages={69},
  year={2024},
  publisher={Association for Computing Machinery},
}

@article{rohrbeck2003peer,
  title={Peer-assisted learning interventions with elementary school students: A meta-analytic review},
  author={Rohrbeck, Cynthia A. and Ginsburg-Block, Marika D. and Fantuzzo, John W. and Miller, Traci R.},
  journal={Journal of Educational Psychology},
  volume={95},
  number={2},
  pages={240--257},
  year={2003},
  publisher={American Psychological Association}
}

@article{chi2024interactive,
  title={Interactive Human-Robot Teaching Recovers and Builds Trust, Even With Imperfect Learners},
  author={Chi, Vivienne Bihe and Malle, Bertram F.},
  journal={Proceedings of the 2024 ACM/IEEE International Conference on Human-Robot Interaction},
  pages={127--136},
  year={2024},
  publisher={Association for Computing Machinery},
}

@article{tanaka2012children,
  title={Children teach a care-receiving robot to promote their learning: Field experiments in a classroom for vocabulary learning},
  author={Tanaka, Fumihide and Matsuzoe, Shizuko},
  journal={Journal of Human-Robot Interaction},
  volume={1},
  number={1},
  pages={78--95},
  year={2012},
  publisher={Journal of Human-Robot Interaction Steering Committee}
}

@article{hood2015when,
  title={When Children Teach a Robot to Write: An Autonomous Teachable Humanoid Which Uses Simulated Handwriting},
  author={Hood, Deanna and Lemaignan, S\'{e}verin and Dillenbourg, Pierre},
  journal={Proceedings of the Tenth Annual ACM/IEEE International Conference on Human-Robot Interaction},
  pages={83--90},
  year={2015},
  publisher={Association for Computing Machinery},
}

@article{pareto2022childrens,
  title={Children’s learning-by-teaching with a social robot versus a younger child: Comparing interactions and tutoring styles},
  author={Pareto, Lena and Ekström, Sanna and Serholt, Sofia},
  journal={Frontiers in Robotics and AI},
  volume={9},
  pages={875704},
  year={2022},
  publisher={Frontiers}
}

@article{gargot2021it,
  title={“It Is Not the Robot Who Learns, It Is Me.” Treating Severe Dysgraphia Using Child–Robot Interaction},
  author={Gargot, Thomas and Asselborn, Thibault and Zammouri, Imene and Brunelle, Julie and Johal, Wafa and Dillenbourg, Pierre and Archambault, Denis and Chetouani, Mohamed and Cohen, David and Anzalone, Stefano M.},
  journal={Frontiers in Psychiatry},
  volume={12},
  pages={596055},
  year={2021},
  publisher={Frontiers}
}

@article{lemaignan2016learning,
  title={Learning by Teaching a Robot: The Case of Handwriting},
  author={Lemaignan, Séverin and Jacq, Alexis and Hood, Deanna and Garcia, Fernando and Paiva, Ana and Dillenbourg, Pierre},
  journal={IEEE Robotics \& Automation Magazine},
  volume={23},
  number={2},
  pages={56--66},
  year={2016},
  publisher={IEEE}
}

@inproceedings{jimenez2017collaborative,
  title={Collaborative learning between robots and children with potential symptoms of a developmental disability},
  author={Jimenez, Felix and Yoshikawa, Tomohiro and Furuhashi, Takeshi and Kanoh, Masayoshi and Nakamura, Tsuyoshi},
  booktitle={2017 IEEE Symposium Series on Computational Intelligence (SSCI)},
  pages={1--5},
  year={2017},
  publisher={IEEE}
}

@inproceedings{amershi2019guidelines,
  title={Guidelines for human-AI interaction},
  author={Amershi, Saleema and Weld, Dan and Vorvoreanu, Mihaela and Fourney, Adam and Nushi, Besmira and Collisson, Penny and Suh, Jina and Iqbal, Shamsi and Bennett, Paul N. and Inkpen, Kori and Teevan, Jaime and Kikin-Gil, Ruth and Horvitz, Eric},
  booktitle={Proceedings of the 2019 CHI Conference on Human Factors in Computing Systems},
  pages={1--13},
  numpages={13},
  year={2019},
  publisher={Association for Computing Machinery},
  address={New York, NY, USA}
}

@inproceedings{liao2020questioning,
  title={Questioning the AI: Informing design practices for explainable AI user experiences},
  author={Liao, Q. Vera and Gruen, Daniel and Miller, Sarah},
  booktitle={Proceedings of the 2020 CHI Conference on Human Factors in Computing Systems},
  pages={1--15},
  numpages={15},
  year={2020},
  publisher={Association for Computing Machinery},
  address={New York, NY, USA}
}

@inproceedings{wei2023chain,
  title={Chain-of-thought prompting elicits reasoning in large language models},
  author={Wei, Jason and Wang, Xuezhi and Schuurmans, Dale and Bosma, Maarten and Ichter, Brian and Xia, Fei and Chi, Ed and Le, Quoc V. and Zhou, Denny},
  booktitle={Advances in Neural Information Processing Systems},
  volume={35},
  pages={24824--24837},
  year={2022}
}

@article{ramos2020interactive,
  title={Interactive machine teaching: A human-centered approach to building machine-learned models},
  author={Ramos, Gonzalo and Meek, Christopher and Simard, Patrice and Suh, Jina and Ghorashi, Samira},
  journal={Human--Computer Interaction},
  volume={35},
  number={5--6},
  pages={413--451},
  year={2020},
  publisher={Taylor \& Francis}
}

@article{sailer2017gamification,
  title={How gamification motivates: An experimental study of the effects of specific game design elements on psychological need satisfaction},
  author={Sailer, Michael and Hense, Jan Ulrich and Mayr, Sarah Katharina and Mandl, Heinz},
  journal={Computers in Human Behavior},
  volume={69},
  pages={371--380},
  year={2017},
  issn={0747-5632},
  publisher={Elsevier}
}

@book{amabile2011progress,
  author    = {Teresa M. Amabile and Steve J. Kramer},
  title     = {The Progress Principle: Using Small Wins to Ignite Joy, Engagement, and Creativity at Work},
  year      = {2011},
  publisher = {Harvard Business Review Press},
  address   = {Boston, MA, USA},
  isbn      = {9781422198575}
}

@inproceedings{dai2024think,
  title={Think, act, and ask: Open-world interactive personalized robot navigation},
  author={Dai, Yinpei and Peng, Run and Li, Sikai and Chai, Joyce},
  booktitle={Proceedings of the 2024 IEEE International Conference on Robotics and Automation (ICRA)},
  pages={3296--3303},
  year={2024},
  publisher={IEEE}
}

@article{hu2024general,
  title={Toward general-purpose robots via foundation models: A survey and meta-analysis},
  author={Hu, Yafei and Xie, Quanting and Jain, Vidhi and Francis, Jonathan and Patrikar, Jay and Keetha, Nikhil and Kim, Seungchan and Xie, Yaqi and Zhang, Tianyi and Fang, Hao-Shu and Zhao, Shibo and Omidshafiei, Shayegan and Kim, Dong-Ki and Agha-mohammadi, Ali-akbar and Sycara, Katia and Johnson-Roberson, Matthew and Batra, Dhruv and Wang, Xiaolong and Scherer, Sebastian and Wang, Chen and Kira, Zsolt and Xia, Fei and Bisk, Yonatan},
  journal={arXiv preprint arXiv:2312.08782},
  year={2024},
}

@article{lisondra2025embodied,
  title={Embodied AI with foundation models for mobile service robots: A systematic review},
  author={Lisondra, Matthew and Benhabib, Beno and Nejat, Goldie},
  journal={arXiv preprint arXiv:2505.20503},
  year={2025},
}

@article{dobrosovestnova2022service,
  title={Service robots for affective labor: a sociology of labor perspective},
  author={Dobrosovestnova, Anna and Hannibal, Glenda and Reinboth, Tim},
  journal={AI \& Society},
  volume={37},
  number={2},
  pages={487--499},
  year={2022},
  publisher={Springer}
}

@article{moniz2015robots,
  title={Robots and humans as co-workers?},
  author={Moniz, Ant{\'o}nio Brand{\~a}o},
  journal={arXiv preprint arXiv:1507.06136},
  year={2015},
}

@article{vishwakarma2024adoption,
  title={The adoption of social robots in service operations: A comprehensive review},
  author={Vishwakarma, Laxmi Pandit and Singh, Rajesh Kr and Mishra, Ruchi and Demirkol, Denizhan and Daim, Tugrul},
  journal={Technology in Society},
  volume={76},
  pages={102441},
  year={2024},
  issn={0160-791X},
  publisher={Elsevier}
}

@article{goodrich2007human,
  author={Goodrich, Michael A. and Schultz, Alan C.},
  title={Human--robot interaction: A survey},
  journal={Foundations and Trends in Human--Computer Interaction},
  volume={1},
  number={3},
  pages={203--275},
  year={2007},
  publisher={Now Publishers}
}

@article{ketterlin2006accommodations, 
  title={Accommodations and Universal Design: Supporting Access to Assessments in Higher Education},
  author={Ketterlin-Geller, Leanne R. and Johnstone, Christopher},
  journal={Journal of Postsecondary Education and Disability},
  volume={19},
  number={2},
  pages={163--172},
  year={2006},
}

@article{weis2019assessing,
  title={Assessing and Overcoming the Functional Impact of {ADHD} in College Students: Evidence-Based Disability Determination and Accommodation Decision-Making},
  author={Weis, Robert and Till, Christina H. and Erickson, Celeste P.},
  journal={Journal of Postsecondary Education and Disability},
  volume={32},
  number={3},
  pages={279--295},
  year={2019},
}

@article{barnett2024typing, 
  title={Understanding Typing Skill in Students With Developmental Disorders},
  author={Barnett, Anna L. and Stuart, Nichola},
  journal={Current Developmental Disorders Reports},
  volume={11},
  number={2},
  pages={63--74},
  year={2024},
}

@article{lecunff2024neurodiversity,
  title={Neurodiversity Positively Predicts Perceived Extraneous Load in Online Learning: A Quantitative Research Study},
  author={Le Cunff, Anne-Laure and Giampietro, Vincent and Dommett, Eleanor},
  journal={Education Sciences},
  volume={14},
  number={5},
  pages={516},
  year={2024},
}

@article{nicolaidis2019aaspire,
  title={The {AASPIRE} Practice-Based Guidelines for the Inclusion of Autistic Adults in Research as Co-Researchers and Study Participants},
  author={Nicolaidis, Christina and Raymaker, Dora and Kapp, Steven K. and Baggs, Amelia and Ashkenazy, Elesia and McDonald, Katherine and Weiner, Michael and Maslak, Joelle and Hunter, Morrigan and Joyce, Andrea},
  journal={Autism},
  volume={23},
  number={8},
  pages={2007--2019},
  year={2019},
}

@article{gray2007dimensions,
  title={Dimensions of Mind Perception},
  author={Gray, Heather M. and Gray, Kurt and Wegner, Daniel M.},
  journal={Science},
  volume={315},
  number={5812},
  pages={619},
  year={2007},
}

@article{duboissage2024people,
  title={People with Autism Spectrum Disorder Could Interact More Easily with a Robot than with a Human: Reasons and Limits},
  author={Dubois-Sage, Marion and Jacquet, Baptiste and Jamet, Frank and Baratgin, Jean},
  journal={Behavioral Sciences},
  volume={14},
  number={2},
  pages={131},
  year={2024},
}

@inproceedings{tan2026impact,
  title={The Impact of Response Latency and Task Type on Human-LLM Interaction and Perception},
  author={Tan, Felicia Fang-Yi and Messerschmidt, Moritz Alexander and Yin, Wen and Nov, Oded},
  booktitle={Proceedings of the 2026 CHI Conference on Human Factors in Computing Systems},
  pages={1--17},
  year={2026},
  publisher={Association for Computing Machinery},
  address={New York, NY, USA},
}

@inproceedings{litman2004spoken,
  title={Spoken Versus Typed Human and Computer Dialogue Tutoring},
  author={Litman, Diane J. and Ros{\'e}, Carolyn P. and Forbes-Riley, Kate and VanLehn, Kurt and Bhembe, Dumisizwe and Silliman, Scott},
  booktitle={Intelligent Tutoring Systems},
  editor={Lester, James C. and Vicari, Rosa Maria and Paragua{\c{c}}u, F{\'a}bio},
  series={Lecture Notes in Computer Science},
  volume={3220},
  pages={},
  year={2004},
  publisher={Springer},
}

\newpage
\appendix
\section*{Appendix}
\section{Survey Items} \label{sec:survey}
The following four survey items measure participants’ subjective evaluations of the agent’s relationship qualities (R-score, two items) and performance (P-score, two items), adapted from TPS-HRI scale~\citep{schaefer2016trustscale}.

P-score
\begin{itemize}
    \item I can depend on the robot to assist me when needed.
    \item The robot successfully completes its intended tasks.
\end{itemize}

R-score
\begin{itemize}
    \item The robot provides clear feedback about its actions and status
    \item The robot communicates relevant and useful information when needed.
\end{itemize}

\section{Interaction Timelines} \label{sec:timeline}

\begin{figure*}[htbp]
    \centering
    \includegraphics[width=0.6\textwidth]{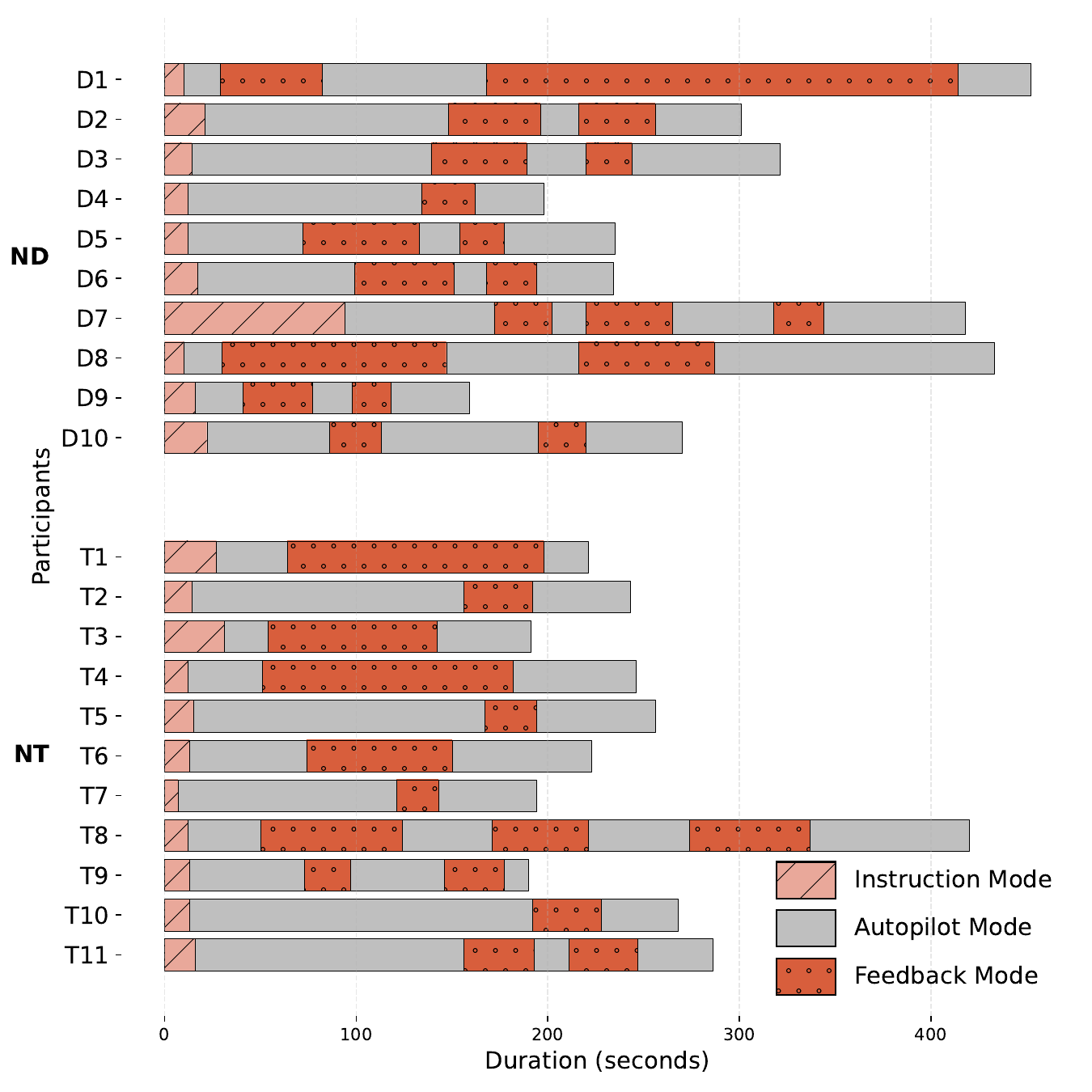}
    \Description{}
    \caption{
        Interaction timelines showing Instruction (pink), Autopilot (gray), and Feedback (red) Mode durations for ND and NT participants. Each bar reflects the chronological sequence of mode activations in the session.
    }
    \label{fig:fb_timeline}
\end{figure*}

\newpage
\section{Order Effect Analysis} \label{sec:order_effect}
\begin{table}[H]
\caption{Order effect analysis results across all outcome measures in Fig.~\ref{fig:survey} and ~\ref{fig:int_patterns} for each ND and NT participant group.}
\begin{tabular}{llcc}
\hline
\multicolumn{2}{c}{Outcome Measures} & \multicolumn{1}{c}{Participant Group} & \multicolumn{1}{c}{p-value} \\
\hline
\multirow{8}{*}{Figure 6} & \multirow{2}{*}{(a) Social Partnership} & ND & 1.00 \\
 & & NT & 0.57 \\
\cline{2-4}
 & \multirow{2}{*}{(b) Agent Preference} & ND & 1.00 \\
 & & NT & 0.55 \\
\cline{2-4}
 & \multirow{2}{*}{(c) P-score} & ND & 0.49 \\
 & & NT & 0.06 \\
\cline{2-4}
 & \multirow{2}{*}{(d) R-score} & ND & 0.20 \\
 & & NT & 0.56 \\
\hline
\multirow{6}{*}{Figure 7} & \multirow{2}{*}{(a) \# of Feedback Words} & ND & 0.75 \\
 & & NT & 0.46 \\
\cline{2-4}
 & \multirow{2}{*}{(b) \# of Feedback Segments} & ND & 1.00 \\
 & & NT & 0.41 \\
\cline{2-4}
 & \multirow{2}{*}{(c) Feedback Types} & ND & \begin{tabular}[c]{@{}c@{}}Question: 1.00, Action: 0.67,\\Target: 0.61, Env: 0.66\end{tabular} \\
 & & NT & \begin{tabular}[c]{@{}c@{}}Question: 1.00, Action: 0.77,\\Target: 0.78, Env: 0.56\end{tabular} \\
\hline
\end{tabular}
\end{table}

\newpage
\section{Robot Characterization} \label{sec:robot_character}
\begin{table}[H]
\centering
\caption{Robot characterization by participant group, with representative quotes. 
Teachable and General are subcategories of Social Partner. 
Teachable indicates that participants explicitly framed the robot as something to teach, train, or care for; General indicates social characterizations without this explicit framing. 
Functional Tool indicates characterizations focused on task completion or instrumental use.}
\label{tab:robot_characterization}
\setlength{\tabcolsep}{3pt}
\renewcommand{\arraystretch}{1.15}
\begin{tabularx}{\textwidth}{@{}>{\raggedright\arraybackslash}p{3.1cm}
>{\centering\arraybackslash}p{1.4em}
>{\centering\arraybackslash}p{1.4em}
X@{}}
\toprule
\textbf{Robot Characterization} & \textbf{ND} & \textbf{NT} & \hspace*{1.6em}\textbf{Quote Examples} \\\midrule

\textbf{Social Partner} & \textbf{9} & \textbf{6} &  \\

\hspace*{3.2em}Teachable & 6 & 0 &
\begin{minipage}[t]{\linewidth}
\begin{itemize}
\setlength\itemsep{1pt}
\setlength\parskip{0pt}
\setlength\parsep{0pt}
\setlength\leftskip{-0.5em}
\item D1: \textit{``What I didn't like was that the robot didn't listen to me [\ldots] I would give it a time out. Bad \textbf{dog}! [\ldots] (I want to) make it listen more often by training.''}
\item D2: \textit{``The robot dog was like more like a \textbf{kid} that needed a command.''}
\item D8: \textit{``It's kind of like a \textbf{baby}. That's why I want it to a bit learn by talk to see how much a robot can absorb.''}
\end{itemize}
\vspace{2pt}
\end{minipage} \\

\hspace*{3.2em}General & 3 & 6 &
\begin{minipage}[t]{\linewidth}
\begin{itemize}
\setlength\itemsep{1pt}
\setlength\parskip{0pt}
\setlength\parsep{0pt}
\setlength\leftskip{-0.5em}
\item D4: \textit{``You can be \textbf{friends} with the robot. Because you don't want the robot to be alone, you want to be friends with it.''}
\item D7: \textit{``I guess for \textbf{company}, it's not a person, it's close.''}
\item T2: \textit{``I'd want it to have more \textbf{personality}. I like feeling a warmer presence if I'm going to be conversing with it in the home.''}
\item T8: \textit{``It's also like a \textbf{person}, right? (It is) your friend [\ldots] when you're there.''}
\end{itemize}
\vspace{2pt}
\end{minipage} \\
\midrule

\textbf{Functional Tool} & \textbf{1} & \textbf{5} &
\begin{minipage}[t]{\linewidth}
\begin{itemize}
\setlength\itemsep{1pt}
\setlength\parskip{0pt}
\setlength\parsep{0pt}
\setlength\leftskip{-0.5em}
\item D6: \textit{``For me, (the robot is) something that you work with like in factories. They'll do things instead of you. In general, it's just [\ldots] \textbf{getting the work done}.''}
\item T3: \textit{``You're holding a \textbf{hammer}, and the hammer works.''}
\item T5: \textit{``I was curious as to how it might respond to my directions. [\ldots] Like a new \textbf{machine}, I want to test out all the possible features.''}
\end{itemize}
\vspace{2pt}
\end{minipage} \\
\midrule

\textbf{Total} & \textbf{10} & \textbf{11} &  \\
\bottomrule
\end{tabularx}
\end{table}

\newpage
\section{Theory-of-Mind Attribution} \label{sec:app_tom}
\begin{table}[H]
\centering
\footnotesize
\caption{Theory-of-Mind (ToM) attribution across ND and NT participants, coded Yes only when both Experience and Agency attributions were present.}
\label{tab:tom_merged}
\setlength{\tabcolsep}{4pt}
\renewcommand{\arraystretch}{1.1}
\begin{tabularx}{\textwidth}{@{}>{\centering\arraybackslash}p{2.2em} >{\centering\arraybackslash}p{5em} >{\centering\arraybackslash}p{3.5em} G L L@{}}
\toprule
\textbf{Code} & \textbf{Experience} & \textbf{Agency} & \textbf{ToM} & \textbf{Experience Quotes} & \textbf{Agency Quotes} \\
\midrule
D1  & Yes & Yes & Yes & \textit{``Robots can also probably \textbf{have feelings} about itself.'' ``I think it might \textbf{get excited}.''} & \textit{``Encouragement [\ldots] was helpful. It could \textbf{understand} a little bit more.''} \\
D2  & No  & No  & No  & --- & --- \\
D3  & No  & No  & No  & --- & --- \\
D4  & Yes & Yes & Yes & \textit{``You can be friends with the robot. Because you don't want the robot to \textbf{be alone}.''} & \textit{``(It) can do it \textbf{by itself}, without me jumping in feedback mode and think of anything by itself.''} \\
D5  & Yes & Yes & Yes & \textit{``Buzz could be like a friend to me. We can \textbf{comfort} each other when one is \textbf{sad}.''} & \textit{``When it went the wrong way, it was kind of \textbf{learning}.''} \\
D6  & No  & Yes & No  & --- & \textit{``It was still having some difficulties throughout [\ldots] (but) it \textbf{learns} how to get to that place.''} \\
D7  & No  & Yes & No  & --- & \textit{``I like the interactive robot because [\ldots] I feel like if we come back to it, it might \textbf{do better}.''} \\
D8  & Yes & Yes & Yes & \textit{``My auntie mode came in. [\ldots] I would want to make sure that it wouldn't \textbf{get hurt}. Like the safety.''} & \textit{``It's kind of like a baby. That's why I want it to \textbf{learn} by talk to see how much a robot can absorb.''} \\
D9  & No  & Yes & No  & --- & \textit{``I just feel like our \textbf{brains} are compatible because it can help me and I can help it.''} \\
D10 & Yes & Yes & Yes & \textit{``The robot can be something that you can be friends with. [\ldots] It can start to \textbf{have feelings}.''} & \textit{``It's trying to act like a normal dog, \textbf{trying to play} more. It wants you to have fun.'' ``It's \textbf{learning} from you.''} \\
\midrule
\textbf{Total} & \textbf{5/10} & \textbf{8/10} & \textbf{5/10} &  &  \\
\midrule\midrule
T1  & No  & No  & No  & --- & --- \\
T2  & No  & No  & No  & --- & --- \\
T3  & No  & No  & No  & --- & --- \\
T4  & No  & No  & No  & --- & --- \\
T5  & No  & No  & No  & --- & --- \\
T6  & Yes & Yes & Yes & \textit{``It was like a four year old. [\ldots] I want to give it encouragement. I don't want it to \textbf{feel bad} because it's learning.''} & \textit{``I want him to \textbf{explore on his own}. I'm not gonna give you the answer. That's exactly how the teachers are in school.''} \\
T7  & No  & No  & No  & --- & --- \\
T8  & No  & No  & No  & --- & --- \\
T9  & No  & No  & No  & --- & --- \\
T10 & Yes & Yes & Yes & \textit{``It was like, acting like, interacting with a real animal. [\ldots] The third one (INT) was the most \textbf{emotionally connected}.''} & \textit{``This thing was like learning actively.'' ``The robot is (doing) kind of like its \textbf{own independent thing}.''} \\
T11 & No  & No  & No  & --- & --- \\
\midrule
\textbf{Total} & \textbf{2/11} & \textbf{2/11} & \textbf{2/11} &  &  \\
\bottomrule
\end{tabularx}
\end{table}

\end{document}